%% file: main.tex
\documentclass[10pt,a4paper]{article}

\usepackage[left=22.5mm,right=22.5mm,top=22mm,bottom=22mm]{geometry}
\usepackage{amsmath,amssymb,mathtools}
\usepackage{graphicx}
\usepackage{booktabs}
\usepackage{array}
\usepackage{xcolor}
\usepackage[numbers,super,sort&compress,comma]{natbib}
\usepackage{setspace}
\usepackage{placeins}
\usepackage[colorlinks=true,linkcolor=navy,citecolor=navy,urlcolor=navy]{hyperref}

\definecolor{navy}{HTML}{0F4D92}
\definecolor{slate}{HTML}{475569}
\definecolor{rulegray}{HTML}{CBD5E1}

\makeatletter
\newcommand{\figcap}[2]{%
  \refstepcounter{figure}%
  \vspace{4pt}%
  {\small\noindent\textbf{\sffamily Fig.\ #1 \textbar\ #2}\par}%
  \vspace{2pt}%
}
\newcommand{\edfigcap}[2]{%
  \vspace{4pt}%
  {\small\noindent\textbf{\sffamily Extended Data Fig.\ #1 \textbar\ #2}\par}%
  \vspace{2pt}%
}
\newcommand{\edtabcap}[2]{%
  {\small\noindent\textbf{\sffamily Extended Data Table\ #1 \textbar\ #2}\par}%
  \vspace{4pt}%
}
\renewcommand{\section}{\@startsection{section}{1}{\z@}{14pt plus 2pt minus 2pt}{4pt}{\large\bfseries\sffamily\color{black}}}
\renewcommand{\subsection}{\@startsection{subsection}{2}{\z@}{10pt plus 2pt minus 1pt}{2.5pt}{\normalsize\bfseries\sffamily\color{black}}}
\makeatother

\newcounter{edfigure}
\newcounter{edtable}

\input{frontmatter}

\begin{document}

\paperHeader
\vspace{8pt}

{\small\bfseries\sffamily Abstract\par}
\vspace{-2pt}
\noindent\fcolorbox{rulegray}{white}{%
\parbox{\dimexpr\textwidth-2\fboxsep-2\fboxrule\relax}{%
\vspace{3pt}
\small Predicting quasiparticle minibands in twisted two-dimensional moir\'e semiconductors requires coupling non-local van der Waals lattice relaxation with hybrid-functional spin--orbit Hamiltonians. However, diffuse numerical atomic orbital bases needed for accurate hybrid exchange introduce severe overlap ill-conditioning that drives single-stage real-space neural Hamiltonians into unphysical ghost states near the Fermi level. Here we introduce a two-stage equivariant framework combining a physics-controlled force field with an $O(3)$ spinor Hamiltonian network pretrained on multi-block real-space matrices and fine-tuned directly in Bloch spectral space under canonical overlap truncation and a Fermi-normalized Sylvester inertia barrier. Across family-disjoint four-element transition-metal dichalcogenide benchmarks (MoS$_2$, WS$_2$, MoSe$_2$, WSe$_2$), our three-seed Hamiltonian committee achieves 0.131\,meV matrix error and 6.73\,meV band-gap error (18.1-fold below a single-stage baseline), while Lebedev quadrature cuts peak training memory by 41.8--74.4\% and accelerates large-graph steps 3.2--3.9-fold over controlled $E(3)$ and $SO(2)$ baselines, recovering experimental band alignments across nine benchmarked bilayer interfaces.
\vspace{3pt}
}}
\vspace{10pt}

Twisted bilayers of semiconducting transition-metal dichalcogenides (TMDs) host moir\'e superlattices in which atomic reconstruction and spin--orbit-coupled electronic structure are strongly intertwined\cite{Naik2018MoireFlatbands,Li2021NatMater,Guo2025Nature,Xia2025Nature}. At small twist angles, in-plane strain relaxation expands low-energy stacking domains and concentrates shear into narrow soliton walls accompanied by out-of-plane buckling on the scale of ${\sim}0.05$\,\AA. Because interlayer hybridization responds exponentially to local spacing, rigid-lattice models misorder competing $\Gamma$, $K$ and $Q$ valleys, while spin--orbit coupling (SOC) simultaneously splits valence bands by hundreds of millielectronvolts and narrows moir\'e minibands by tens of millielectronvolts\cite{Pei2023,Li2021NatCommun}. First-principles descriptions therefore require both non-local van der Waals forces for accurate stacking relaxation and screened hybrid exchange with full relativistic SOC to avoid the systematic band-gap and band-offset errors of semi-local density functional theory (DFT)\cite{Berland2014vdWDFcx,Heyd2003HSE,Kang2013APL,Amin2015}. Yet the $O(N^3\text{--}N^4)$ scaling of hybrid-functional DFT restricts direct calculations to small unit cells, far below the $10^3\text{--}10^4$ atoms required to resolve reconstructed moir\'e superlattices.

Equivariant machine-learning interatomic potentials\cite{Batatia2024MACEMP0,Yang2024MatterSim,Park2024SevenNet} and neural electronic Hamiltonians\cite{Li2022DeepH,Gong2023DeepHE3,Zhong2023HamGNN,Wang2024DeepH2,Zhong2024UniversalKSH,Zhong2026UniHamGNN,Qian2026MACE} have demonstrated sub-millielectronvolt matrix regression for compact atomic-orbital bases, and hybrid-functional equivariant models have been demonstrated for single-material and selected periodic systems\cite{Tang2024DeepHHybrid}. However, scaling neural Hamiltonians to multi-element, fully relativistic hybrid-functional datasets computed with diffuse triple-$\zeta$ doubly polarized (8\,Bohr TZDP) numerical atomic orbitals exposes two coupled bottlenecks that remain unresolved. First, diffuse tails and long-range localized resolution of the identity (LRI) exchange\cite{Lin2020ABACUSLRI} yield near-singular overlap matrices $S(\mathbf{k})$ under compressive and rippled distortions ($\kappa(S) > 3\times 10^4$). In this ill-conditioned regime, sub-millielectronvolt real-space prediction residuals can be amplified during generalized diagonalization into spurious high-energy modes that cross the Fermi level, shifting the occupied band index and causing electronvolt-scale band-gap failures\cite{Yin2025NextHAM}. Second, representing 88 spinor orbitals per transition-metal atom across tens of thousands of periodic edges inflates activation memory and step latency across both $O(3)$ Clebsch--Gordan tensor products and local-coordinate $SO(2)$ transformers, making it unclear which equivariant parameterization lies on the accuracy--compute Pareto frontier for interlayer and SOC-resolved moir\'e electronics.

\begin{figure}[!t]
  {\centering\includegraphics[width=\textwidth]{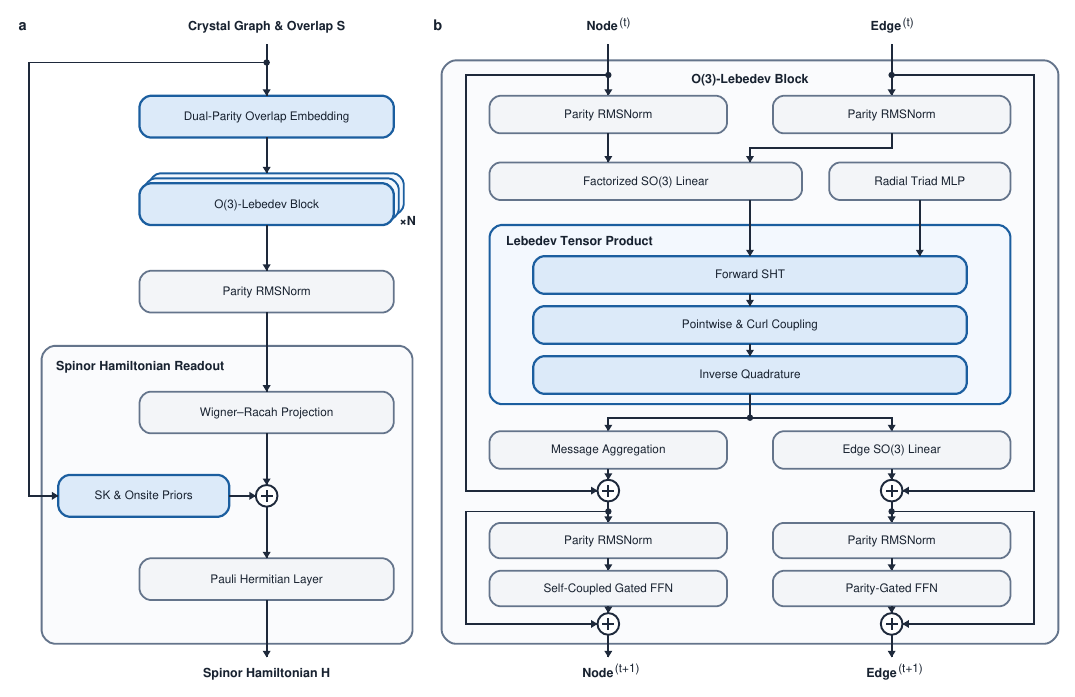}\par}
  \figcap{1}{Architecture of the \texttt{O(3)-Lebedev} spinor Hamiltonian network.}
  \label{fig:1}
  {\small\setstretch{1.05}\noindent\textbf{a}, Overall forward architecture. Starting from a periodic crystal graph ($\{\mathbf{r}_i, Z_i\}$) and analytical two-centre overlap blocks ($S_{ij}$), the \textbf{Dual-Parity Overlap Embedding} encodes atomic species into polar node features and projects $S_{ij}$ together with dual-axis spherical harmonics ($l_{\mathrm{sh}} \le 4$) onto initial polar and axial edge irreps ($l_{\max} = 6$, $D = 49$). Features pass through $N$ stacked \textbf{O(3)-Lebedev Block} layers ($N = 6$ in \texttt{XL96}; optional two-tier $8.0/9.0$\,\AA\ edge partitioning in Group~I) and a final \textbf{Parity RMSNorm}. Inside \textbf{Spinor Hamiltonian Readout}, \textbf{Wigner--Racah Projection} ($J \in [0, 6]$) maps node and edge irreps onto the shared $6s3p3d2f$ orbital template, adds analytical \textbf{SK \& Onsite Priors} via a residual bypass from the input crystal graph ($\oplus$), and passes through the \textbf{Pauli Hermitian Layer} to output four-channel spinor blocks $[H_0^{\mathrm{re}}, H_y^{\mathrm{im}}, H_z^{\mathrm{im}}, H_x^{\mathrm{im}}]$. \textbf{b}, Zoomed $t$-th \textbf{O(3)-Lebedev Block}. Normalized \textbf{Node} and \textbf{Edge} streams pass through \textbf{Factorized SO(3) Linear} (zero axial bias) alongside \textbf{Radial Triad MLP} weights into the shared \textbf{Lebedev Tensor Product} (110-point order-17 sphere: \textbf{Forward SHT}, even pointwise $f \cdot g$ and odd surface-curl $\hat{\mathbf{n}}\cdot(\nabla_{S^2} f \times \nabla_{S^2} g)$ interactions in \textbf{Pointwise \& Curl Coupling}, and \textbf{Inverse Quadrature}). The shared output branches symmetrically in parallel to \textbf{Message Aggregation} and \textbf{Self-Coupled Gated FFN} on nodes, and \textbf{Edge SO(3) Linear} and \textbf{Parity-Gated FFN} on edges, each wrapped in pre-normalized residual skips ($\oplus$). Dataset splits and basis conditioning appear in Extended Data Fig.~\ref{edfig:1}.\par}
\end{figure}

Here we investigate how a modular $O(3)$ quadrature architecture, physics-controlled force-field supervision and two-stage real-to-Bloch spectral stabilization address these bottlenecks together across the four-element bilayer TMD family (MoS$_2$, WS$_2$, MoSe$_2$, WSe$_2$; all ten homobilayer and heterobilayer interfaces) under strict family-disjoint evaluation (Fig.~\ref{fig:1}a,b; Extended Data Fig.~\ref{edfig:1}). First, we detail the \texttt{O(3)-Lebedev} spinor Hamiltonian network module by module, separating analytical physical priors from equivariant spherical-quadrature interaction layers. Second, through a 35-run ablation on MoS$_2$ and a 2,015-frame four-element blind test, we establish the \texttt{EquiformerV3-vdW} force field combining the \textbf{ZBL Repulsion Bridge}, \textbf{Periodic C6 Dispersion Head} and \textbf{Layer-COM \& Stacking Loss}. Third, we isolate the diffuse-basis ghost-band failure mode using a \textbf{Canonical Overlap Truncation} sweep and a warm-started \textbf{Real-Space Multi-Block Pretraining} (\textbf{S1}) to \textbf{Bloch Spectral Fine-Tuning} (\textbf{S2}) trajectory incorporating a \textbf{Sylvester Inertia Barrier}, evaluating the three-seed committee on a frozen 269-structure blind test. Fourth, we benchmark 13 controlled architectural variants spanning $O(3)$ Clebsch--Gordan, \texttt{O(3)-Lebedev}, $E(3)$ tensor-product (DeepH-E3-style) and local-frame $SO(2)$ (DeepH-2-style) designs under identical splits, precision and optimizer budgets. Fifth, we calibrate out-of-sample committee uncertainty across 88 relaxed moir\'e supercells down to $1.16^\circ$ (4,902 atoms) and 31 four-valley perturbative anchors, and compare 43 inertia-certified relaxed moir\'e bilayers uniformly across all nine experimentally benchmarked interfaces.

\section*{Results}

\subsection*{Modular O(3)-Lebedev spinor Hamiltonian architecture}

To represent diffuse relativistic hybrid-functional Hamiltonians without dense Wigner-$3j$ memory bottlenecks, we organize \texttt{O(3)-Lebedev} into three stages (Fig.~\ref{fig:1}a). Given $\{\mathbf{r}_i, Z_i\}$ and two-centre overlap blocks $S_{ij}$, \textbf{Dual-Parity Overlap Embedding} maps species to polar node irreps (zero initial axial features), constructs radial Bessel bases and dual-axis spherical harmonics ($l_{\mathrm{sh}} \le 4$), and projects $S_{ij}$ via Wigner-$3j$ maps onto polar and axial edge irreps ($l_{\max} = 6$, $D = 49$, width $96$ in \texttt{XL96}). Features traverse $N = 6$ \textbf{O(3)-Lebedev Block} layers—on full $9.0$\,\AA\ graphs (Group~G) or $8.0/9.0$\,\AA\ tiers (Group~I)—and a final \textbf{Parity RMSNorm}. In \textbf{Spinor Hamiltonian Readout}, \textbf{Wigner--Racah Projection} ($J \in [0, 6]$) maps node and edge irreps onto the $6s3p3d2f$ orbital template, adds \textbf{SK \& Onsite Priors} (Slater--Koster baseline, $\tfrac{1}{2}(\epsilon_i+\epsilon_j)S_{ij}$ and atomic shell references) via a residual bypass ($\oplus$), and passes through the \textbf{Pauli Hermitian Layer} to emit $[H_0^{\mathrm{re}}, H_y^{\mathrm{im}}, H_z^{\mathrm{im}}, H_x^{\mathrm{im}}]$.

Each \textbf{O(3)-Lebedev Block} (Fig.~\ref{fig:1}b) updates \textbf{Node} and \textbf{Edge} streams in one shared pass. After \textbf{Parity RMSNorm}, \textbf{Factorized SO(3) Linear} fuses normalized source, destination and edge irreps (zero axial bias preserves $O(3)$ parity), while \textbf{Radial Triad MLP} supplies multi-head $(l_1, l_2, l_{\mathrm{out}})$ weights. Unlike local-frame $SO(2)$ transformers requiring sequential rotations, each edge evaluates one shared \textbf{Lebedev Tensor Product} on the 110-point order-17 sphere: \textbf{Forward SHT} samples spherical fields and tangent gradients, \textbf{Pointwise \& Curl Coupling} applies even-parity products ($f \cdot g$) and odd-parity surface curls ($\hat{\mathbf{n}}\cdot(\nabla_{S^2} f \times \nabla_{S^2} g)$), and \textbf{Inverse Quadrature} integrates back to $(l, m)$ irreps. Outputs branch symmetrically to \textbf{Message Aggregation} and \textbf{Self-Coupled Gated FFN} on nodes, and \textbf{Edge SO(3) Linear} and \textbf{Parity-Gated FFN} on edges, each wrapped in residual skips ($\oplus$) and \textbf{Parity RMSNorm}.

\subsection*{Physics-controlled van der Waals force field for moir\'e relaxation}

\begin{figure}[!tbp]
  {\centering\includegraphics[width=\textwidth]{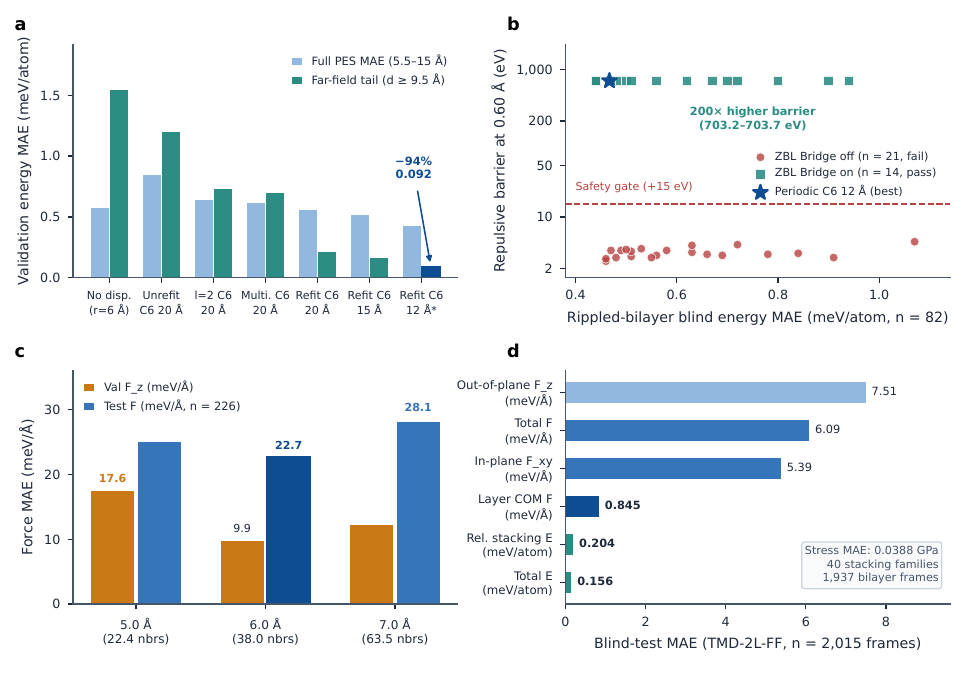}\par}
  \figcap{2}{Physics-controlled force-field ablations and four-element blind-test accuracy.}
  \label{fig:2}
  {\small\setstretch{1.06}\noindent\textbf{a}, Validation interlayer potential-energy-surface (PES) MAE ($d_z = 5.5\text{--}15.0$\,\AA) and far-field tail MAE ($d_z \ge 9.5$\,\AA) across representative dispersion heads on \texttt{MoS2-FF-Ablation} ($n = 245$ validation frames). Self-consistent full-periodic refitting (\textbf{Periodic C6 Dispersion Head}) at a $12$\,\AA\ outer cutoff (asterisk, overall best run) cuts far-field error by 94\% relative to the dispersion-free $6.0$\,\AA\ baseline. \textbf{b}, Extreme bond-compression barrier at $0.60$\,\AA\ (logarithmic scale; $+15$\,eV safety threshold dashed) versus blind-test energy MAE on anisotropic rippled bilayers ($n = 82$ frames) across all 35 ablation runs: 21 models without the \textbf{ZBL Repulsion Bridge} fail ($+2.5$ to $+4.6$\,eV), whereas all 14 bridge-equipped models pass ($+703.2$ to $+703.7$\,eV); star marks the winning $12$\,\AA\ \textbf{Periodic C6} configuration. \textbf{c}, Sensitivity to \textbf{EquiformerV3 Trunk} cutoff radius $r_{\max}$ comparing validation out-of-plane force ($F_z$) and blind-test total force ($n = 226$ frames), showing why $6.0$\,\AA\ balances interlayer shell coverage against neighbour dilution. \textbf{d}, Family-disjoint blind-test MAE of the four-element \texttt{EquiformerV3-vdW} model on \texttt{TMD-2L-FF} ($n = 2{,}015$ frames, $49{,}074$ atoms, $40$ stacking families; $1{,}937$ bilayer frames for layer-COM net force; stress MAE $0.0388$\,GPa).\par}
\end{figure}

Accurate moir\'e electronic structure begins with lattice geometries that reproduce both sub-millielectronvolt stacking energetics and out-of-plane soliton corrugations without collapsing under extreme local strain. Before scaling to all four elements, we ran 35 controlled 500-epoch ablations on the single-material \texttt{MoS2-FF-Ablation} dataset ($1{,}765$ training, $245$ validation and $226$ blind-test frames; \texttt{vdW-DF-cx}\cite{Berland2014vdWDFcx} reference; Supplementary Note~1 and Supplementary Table~1) under strict FP32 precision. Three physical design constraints proved decisive (Fig.~\ref{fig:2}).

First, short-range message passing alone cannot recover asymptotic interlayer dispersion, yet na\"ively adding an isotropic $20$\,\AA\ $C_6$ tail introduces unscreened intralayer artefacts under periodic boundary conditions. Relative to a pure short-range $6.0$\,\AA\ baseline (far-field $d_z \ge 9.5$\,\AA\ tail MAE $1.551$\,meV\,atom$^{-1}$, full potential-energy-surface [PES] MAE $0.58$\,meV\,atom$^{-1}$), an unrefitted minimum-image dispersion table at $20$\,\AA\ degraded the PES MAE to $0.85$\,meV\,atom$^{-1}$ because it omitted $53\%$ of outer periodic images and overestimated $C_6$ by $2.1\times$ under full periodic summation (Fig.~\ref{fig:2}a). Introducing an $O(3)$ $l=2$ quadrupolar anisotropy term or a multipole head suppressed the $20$\,\AA\ tail error to $0.730$ and $0.702$\,meV\,atom$^{-1}$, confirming that the artefact arose from unscreened in-plane periodic pairs ($\varepsilon_\parallel \gg \varepsilon_\perp$). Refitting the $C_6$ parameters self-consistently under the full periodic kernel (\textbf{Periodic C6 Dispersion Head}) reduced the $20$\,\AA\ tail MAE to $0.217$\,meV\,atom$^{-1}$ (well-depth error $0.027$\,meV\,atom$^{-1}$ vs DFT $27.73$\,meV\,atom$^{-1}$), and restricting the outer dispersion cutoff to $12$\,\AA\ (\texttt{[4.5, 6.0, 10.0, 12.0]}\,\AA) delivered the best overall validation score across all 35 runs: far-field tail MAE fell by 94\% to $0.092$\,meV\,atom$^{-1}$, full PES MAE fell to $0.43$\,meV\,atom$^{-1}$, and equilibrium interlayer spacing error vanished ($0.000$\,\AA).

Second, short-range nuclear repulsion bridging (the \textbf{ZBL Repulsion Bridge} on $[0.26, 0.80]$) eliminated unphysical collision softening without degrading equilibrium accuracy. Across all 35 runs, every model lacking the \textbf{ZBL Repulsion Bridge} ($n = 21$) failed the unlabelled $0.60$\,\AA\ bond-compression safety probe (barriers $+2.5$ to $+4.6$\,eV, below the $+15$\,eV gate), whereas all 14 bridge-equipped runs cleared $+703.2$ to $+703.7$\,eV with minimum outward repulsive force $\ge +11.28$\,eV\,\AA$^{-1}$ (Fig.~\ref{fig:2}b). Third, varying the \textbf{EquiformerV3 Trunk} cutoff revealed a sharp optimum at $r_{\max} = 6.0$\,\AA\ ($38.0$ average neighbours; Fig.~\ref{fig:2}c): cutting to $5.0$\,\AA\ severed the first interlayer coordination shell and increased validation $F_z$ MAE by 78\% ($9.88 \to 17.56$\,meV\,\AA$^{-1}$), while extending to $7.0$\,\AA\ ($63.5$ neighbours) diluted angular attention and raised blind-test force MAE from $22.72$ to $28.13$\,meV\,\AA$^{-1}$.

Scaling the winning physics stack to the four-element \texttt{TMD-2L-FF} dataset ($19{,}775$ frames, $348$ families; Extended Data Table~1) with capacity \texttt{L} ($3.12\text{M}$ parameters) and adding the \textbf{Layer-COM \& Stacking Loss} (area-normalized layer centre-of-mass net force plus within-family relative stacking energy) reduced validation force MAE from $5.315$ to $5.153$\,meV\,\AA$^{-1}$. On the sealed, family-disjoint $2{,}015$-frame blind test ($49{,}074$ atoms, $40$ stacking families; Fig.~\ref{fig:2}d), \texttt{EquiformerV3-vdW} achieved $0.1557$\,meV\,atom$^{-1}$ total energy MAE, $0.2037$\,meV\,atom$^{-1}$ relative stacking energy MAE, $6.0931$\,meV\,\AA$^{-1}$ total force MAE ($5.3870$ in-plane, $7.5053$ out-of-plane), $0.8445$\,meV\,\AA$^{-1}$ layer-COM net-force MAE across $1{,}937$ bilayer frames (7.2-fold below per-atom force noise), and $0.0388$\,GPa stress MAE.

\subsection*{Diffuse-basis ghost-band mechanism and two-stage Bloch spectral stabilization}

\begin{figure}[!tbp]
  {\centering\includegraphics[width=\textwidth]{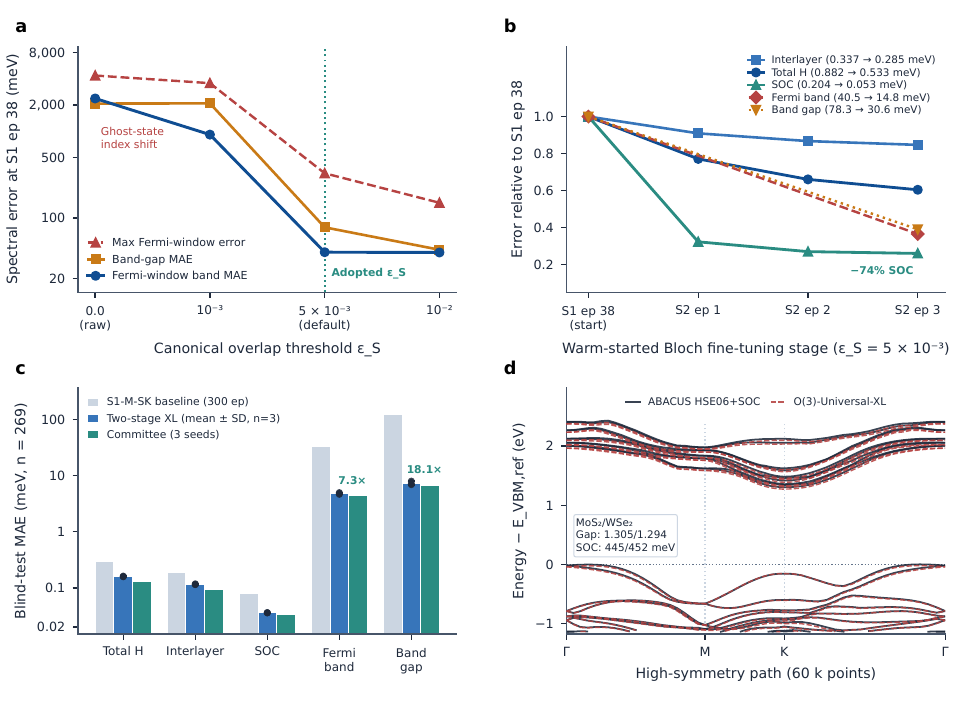}\par}
  \figcap{3}{Diffuse-basis ghost-band elimination, real-to-Bloch stabilization and blind-test performance.}
  \label{fig:3}
  {\small\setstretch{1.06}\noindent\textbf{a}, \textbf{Canonical Overlap Truncation} sweep ($\varepsilon_S \in \{0, 10^{-3}, 5\times 10^{-3}, 10^{-2}\}$) evaluated on the frozen Stage~1 checkpoint (seed 137, epoch~38; logarithmic scale). Removing ill-conditioned diffuse modes ($\kappa(S)$ up to $3.38\times 10^{4}$) drops Fermi-window band MAE from $2{,}384.2$ to $40.5$\,meV and gap MAE from $2{,}080.9$ to $78.3$\,meV at the adopted $\varepsilon_S = 5\times 10^{-3}$. \textbf{b}, Controlled warm-started Stage~2 (\textbf{S2}) fine-tuning trajectory from the identical epoch~38 checkpoint at fixed $\varepsilon_S = 5\times 10^{-3}$, plotted relative to the starting error: within three epochs, SOC error falls by 74\% ($0.2039 \to 0.0530$\,meV), Fermi-window error by 63.5\% ($40.5 \to 14.79$\,meV) and gap error by 61.0\% ($78.3 \to 30.56$\,meV). \textbf{c}, Sealed family-disjoint blind-test MAE ($n = 269$ structures, $54$ families, $6.63\times 10^{9}$ Pauli entries, $\varepsilon_S = 5\times 10^{-3}$) comparing the pre-enrichment single-stage \texttt{S1-M-SK} baseline (300 epochs), two-stage \texttt{O(3)-Universal-XL} single seeds (mean $\pm$ s.d., $n = 3$ seeds with individual points overlaid) and their equal-weight three-seed committee. \textbf{d}, Dense 60-$\mathbf{k}$-point $\Gamma$--M--K--$\Gamma$ \textsc{hse06}+SOC band overlay for a 24-atom MoS$_2$/WSe$_2$ heterobilayer ($1{,}712$ spinor bands, $n_{\mathrm{occ}} = 288$), comparing ABACUS DFT (solid) and \texttt{O(3)-Universal-XL} (dashed).\par}
\end{figure}

Moving from compact atomic-orbital PBE baselines to ABACUS \textsc{hse06}+SOC with diffuse \texttt{8 Bohr TZDP} orbitals and PseudoDojo fully relativistic pseudopotentials\cite{Chen2010ABACUS,vanSetten2018PseudoDojo,Lin2020ABACUSLRI} substantially increases chemical realism (Extended Data Fig.~\ref{edfig:1}b), but creates an acute spectral instability. Early single-stage real-space models achieved sub-millielectronvolt matrix errors yet displayed apparent band and band-gap errors exceeding $2{,}000\text{--}4{,}600$\,meV. To isolate the origin of this discrepancy without retraining, we evaluated a single frozen Stage~1 checkpoint (seed 137, epoch~38) across \textbf{Canonical Overlap Truncation} eigenvalue thresholds $\varepsilon_S \in \{0, 10^{-3}, 5\times 10^{-3}, 10^{-2}\}$ (Fig.~\ref{fig:3}a). In representative compressed bilayer cells (e.g. 12 atoms, matrix dimension $1{,}008$, $n_{\mathrm{occ}} = 184$), the $\Gamma$-point overlap matrix reaches $\lambda_{\min}(S) = 3.11\times 10^{-4}$ and condition number $\kappa(S) = 3.38\times 10^{4}$. Whitening tiny real-space residuals by $S^{-1/2}$ projects error onto nearly linearly dependent diffuse combinations, pushing spurious states below $E_{\mathrm{F}}$ and shifting the occupied band index. Simply raising $\varepsilon_S$ from $0$ to $5\times 10^{-3}$ stripped these redundant modes and dropped Fermi-window band MAE from $2{,}384.2$ to $40.5$\,meV (maximum error $4{,}380.2 \to 328.1$\,meV) and band-gap MAE from $2{,}080.9$ to $78.3$\,meV (and to $43.2$\,meV at $\varepsilon_S = 10^{-2}$). We fix $\varepsilon_S = 5\times 10^{-3}$ uniformly for all subsequent evaluations and note that LRI exact-exchange tails beyond the overlap support are handled via bounded Hermitian projection ($10^{-3}$\,eV tolerance; Supplementary Note~2).

While \textbf{Canonical Overlap Truncation} removes severe inference-time index shifts, real-space loss alone does not directly constrain the low-energy eigenspectrum or prevent redundant modes from drifting across $E_{\mathrm{F}}$ during optimization. To test \textbf{Bloch Spectral Fine-Tuning} (\textbf{S2}) directly from the same checkpoint, we warm-started from \textbf{Real-Space Multi-Block Pretraining} (\textbf{S1}, seed 137, epoch~38) at fixed $\varepsilon_S = 5\times 10^{-3}$ using a low learning rate ($1.5\times 10^{-5}$), the \textbf{Fermi-Weighted Eigenvalue Loss} (weight $0.1$), \textbf{Degenerate Subspace Alignment} ($0.01$) and the $E_{\mathrm{F}}$-normalized \textbf{Sylvester Inertia Barrier} (weight $0.002$; Methods). Within just three epochs of \textbf{S2} (Fig.~\ref{fig:3}b), total real-space $H$ MAE fell from $0.8820$ to $0.5329$\,meV ($-39.6\%$), interlayer MAE fell from $0.3365$ to $0.2850$\,meV ($-15.3\%$), SOC MAE plunged by $74.0\%$ ($0.2039 \to 0.0530$\,meV), Fermi-window band MAE dropped from $40.5$ to $14.79$\,meV ($-63.5\%$) and band-gap MAE dropped from $78.3$ to $30.56$\,meV ($-61.0\%$).

We then trained three full independent seeds ($137, 271, 409$) of the two-stage \texttt{O(3)-Universal-XL} recipe (120 epochs \textbf{S1} + 35 epochs \textbf{S2}) on the enriched \texttt{TMD-2L-HSE-SOC} dataset, which adds 200 targeted non-equilibrium structures across 37 new families (60 interlayer compressions, 87 ripple/shear and 53 thermal frames at 400--650\,K; Supplementary Table~2) strictly to the training split while keeping validation ($n = 227$) and test ($n = 269$) frozen. Evaluated identically at $\varepsilon_S = 5\times 10^{-3}$ on the sealed 269-structure blind test ($54$ families, $6.63\times 10^{9}$ valid Pauli entries; Fig.~\ref{fig:3}c and Extended Data Table~1), the pre-enrichment single-stage medium baseline (\texttt{S1-M-SK}, 300 epochs, Slater--Koster priors\cite{SlaterKoster1954}) failed both spectral acceptance gates ($32.74$\,meV Fermi-window MAE vs $25$\,meV gate; $122.00$\,meV gap MAE vs $50$\,meV gate; $H = 0.2925$\,meV). By contrast, all three two-stage \texttt{XL} seeds outperformed every gate by 5--7-fold ($H = 0.1578\text{--}0.1620$\,meV, interlayer $0.1143\text{--}0.1181$\,meV, SOC $0.0358\text{--}0.0362$\,meV, Fermi band $4.63\text{--}4.97$\,meV, gap $6.87\text{--}7.96$\,meV), even though 29.4\% of the blind test comprises non-equilibrium distortions and 19.7\% moir\'e/twisted supercells. Averaging the three seeds into an equal-weight committee lowered errors further to $H = 0.1310$\,meV ($-55.2\%$ vs \texttt{S1-M-SK}), $H_0 = 0.4252$\,meV, interlayer $0.0957$\,meV, SOC $0.0330$\,meV, Fermi band $4.5025$\,meV ($7.27\times$ reduction) and gap $6.7317$\,meV ($18.12\times$ reduction), reproducing dense 60-$\mathbf{k}$-point \textsc{hse06}+SOC band dispersion and $K$-valley spin splitting accurately (Fig.~\ref{fig:3}d). Note carefully that on the 20 small equilibrium validation cells, a converged 120-epoch \textbf{S1}-only \texttt{XL} run (Group~B, epoch~116) already achieves $8.86$\,meV gap MAE at $\varepsilon_S = 5\times 10^{-3}$ (versus $8.90$\,meV for two-stage seed 409); therefore, we attribute the $18.1\times$ blind-test reduction over \texttt{S1-M-SK} to the complete stabilized recipe (capacity scaling, non-equilibrium data enrichment, \textbf{Canonical Overlap Truncation} and \textbf{S2} fine-tuning) rather than to \textbf{S2} in isolation.

\subsection*{Controlled 13-group equivariant architecture benchmark on hybrid spinor Hamiltonians}

\begin{figure}[!tbp]
  {\centering\includegraphics[width=\textwidth]{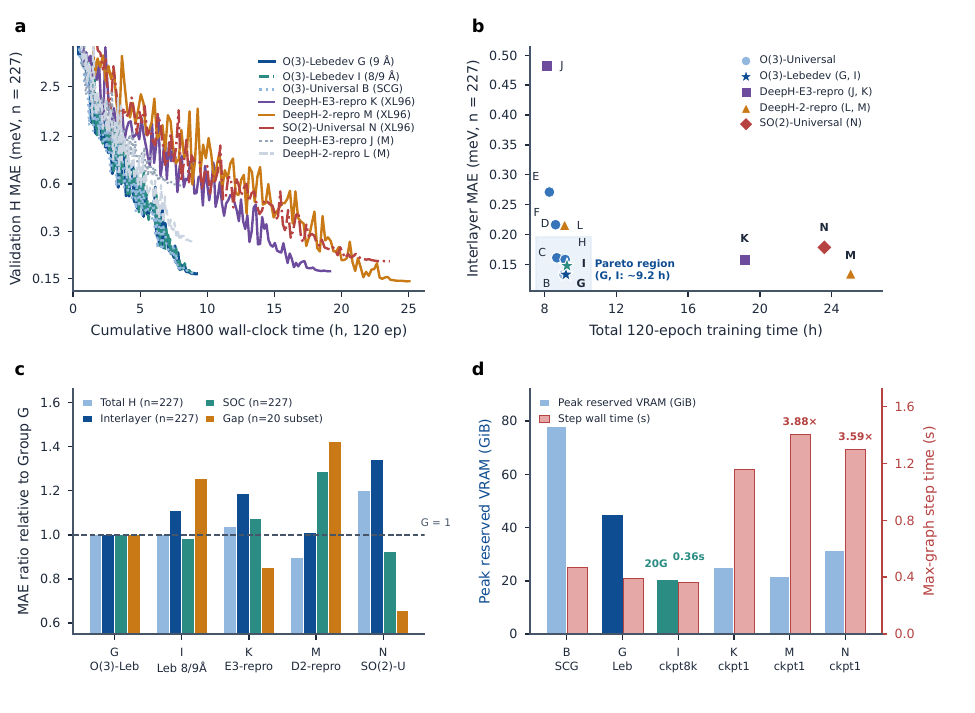}\par}
  \figcap{4}{Controlled 13-group equivariant architecture benchmark on \texttt{TMD-2L-HSE-SOC}.}
  \label{fig:4}
  {\small\setstretch{1.06}\noindent All 13 groups (\textbf{B}--\textbf{N}) share the exact same split, seed ($409$), 120-epoch schedule, strict FP32 precision and TorchInductor execution (zero graph breaks). \textbf{a}, Cumulative H800 wall-clock convergence of full validation $H$ MAE ($n = 227$). \textbf{b}, Accuracy--compute Pareto frontier plotting full-validation interlayer MAE ($n = 227$, $1.50\times 10^{9}$ entries) against total 120-epoch wall-clock time across all 13 variants. Shaded corner highlights \texttt{O(3)-Lebedev} \textbf{G} ($9.0$\,\AA, $0.1329$\,meV, $9.19$\,h) and \textbf{I} ($8.0/9.0$\,\AA, $0.1476$\,meV, $9.25$\,h). \textbf{c}, Channel-specific MAE ratios relative to \textbf{Group~G} ($= 1.0$) across matched \texttt{XL96} paradigm representatives: real-space total $H$, interlayer and SOC metrics span all $n = 227$ validation structures, whereas gap MAE reflects the predefined $n = 20$ small-cell reference subset. \textbf{d}, Peak reserved GPU memory (left axis) and single-step wall time on the largest training supercell (right axis), comparing \textbf{B} (Clebsch--Gordan), \textbf{G} (Lebedev), \textbf{I} (checkpoint threshold 8{,}000 edges) and checkpointed external paradigms \textbf{K}, \textbf{M} and \textbf{N} (threshold 1 edge).\par}
\end{figure}

To determine which equivariant architecture yields the best accuracy--efficiency balance for multi-element spinor Hamiltonians, we completed a 13-group controlled single-stage benchmark (\texttt{Groups~B--N}) on the exact same \texttt{TMD-2L-HSE-SOC} split (seed $409$, $120$ epochs, strict FP32, TorchInductor compilation with zero graph breaks; Fig.~\ref{fig:4} and Extended Data Table~2). Alongside our \texttt{O(3)-Universal} (Clebsch--Gordan, \texttt{Groups~B, C}) and \texttt{O(3)-Lebedev} (\texttt{Groups~D--I}; Fig.~\ref{fig:1}b) variants, we implemented controlled architectural reproductions within the same codebase, loss and optimizer schedule representing the $O(3)$ tensor-product paradigm of DeepH-E3\cite{Gong2023DeepHE3} (\texttt{DeepH-E3-repro}, \texttt{Groups~J, K}), the bond-aligned local-frame $SO(2)$ paradigm of DeepH-2\cite{Wang2024DeepH2} (\texttt{DeepH-2-repro}, \texttt{Groups~L, M}), and a zero-confounder \texttt{SO(2)-Universal} control matching our exact \textbf{SK \& Onsite Priors} and $S_{ij}$ overlap inputs (\texttt{Group~N}). Critically, all real-space matrix metrics cover the full $n = 227$ validation set ($5.20\times 10^{9}$ Pauli entries), whereas online spectral metrics cover only the predefined $n = 20$ small-cell reference subset ($n = 13$ for $K$-SOC).

At default training throughput (${\sim}8.1\text{--}9.2$\,h total wall time; Fig.~\ref{fig:4}a,b), \texttt{O(3)-Lebedev-XL96} (\texttt{Group~G}, $50.17\text{M}$ parameters, $9.0$\,\AA\ full cutoff) outperformed default-capacity \texttt{DeepH-E3-repro-M} (\texttt{Group~J}, $2.87\text{M}$) by $3.64\times$ on total $H$ ($0.1613$ vs $0.5871$\,meV), $3.62\times$ on interlayer coupling ($0.1329$ vs $0.4815$\,meV) and $12.93\times$ on small-cell gap ($8.97$ vs $115.97$\,meV), and outperformed \texttt{DeepH-2-repro-M} (\texttt{Group~L}, $18.95\text{M}$) by $1.60\times$ on total $H$, $1.84\times$ on SOC ($0.0359$ vs $0.0659$\,meV) and $2.43\times$ on gap ($8.97$ vs $21.81$\,meV). Scaling the external paradigms up to matched \texttt{XL96} depth and edge width revealed clear channel--compute trade-offs (Fig.~\ref{fig:4}b,c). \texttt{DeepH-2-repro-XL96} (\texttt{Group~M}, $88.81\text{M}$ parameters, $1.77\times$ larger than \texttt{G}) achieved the lowest full-set total $H$ ($0.1447$\,meV) and $H_0$ ($0.4404$\,meV), yet degraded on SOC ($+28.7\%$: $0.0462$ vs $0.0359$\,meV) and small-cell gap ($+42.6\%$: $12.78$ vs $8.97$\,meV) while requiring $2.73\times$ longer total training ($25.06$\,h vs $9.19$\,h). The zero-confounder \texttt{SO(2)-Universal-XL96} (\texttt{Group~N}, $62.90\text{M}$) achieved the lowest SOC ($0.0332$\,meV) and smallest $n = 20$ gap ($5.91$\,meV), but yielded the worst full-edge \texttt{XL96} interlayer MAE ($0.1786$\,meV, $+34.4\%$ worse than \texttt{G}) in $23.60$\,h ($2.57\times$ slower). \texttt{DeepH-E3-repro-XL96} (\texttt{Group~K}, $15.97\text{M}$) required $19.15$\,h ($2.08\times$ slower) and was $+18.8\%$ worse than \texttt{G} on interlayer coupling ($0.1579$\,meV) and $+7.5\%$ worse on SOC ($0.0385$\,meV).

On memory efficiency and large-graph throughput (Fig.~\ref{fig:4}d), replacing dense Clebsch--Gordan contractions with the \textbf{Lebedev Tensor Product} (\texttt{B} $\to$ \texttt{G}) was accuracy-neutral ($H$: $0.1620 \to 0.1613$\,meV; interlayer: $0.1331 \to 0.1329$\,meV) while reducing peak reserved VRAM by 41.8\% ($78.37 \to 45.60$\,GiB) and eliminating out-of-memory warnings. Adding two-tier $8.0/9.0$\,\AA\ edge partitioning with activation checkpointing above $8{,}000$ edges (\texttt{Group~I}, $53.16\text{M}$) reduced peak memory on the largest training supercell by 74.4\% relative to \texttt{B} ($78.08 \to 20.01$\,GiB) while running $3.20\times$, $3.59\times$ and $3.88\times$ faster per step than checkpointed \texttt{K} ($1.155$\,s), \texttt{N} ($1.295$\,s) and \texttt{M} ($1.401$\,s), respectively. Reducing edge width from $96$ to $64$ (\texttt{Groups~C, D, E}) degraded SOC error by ${\sim}48\%$ ($0.053$\,meV) and was strictly dominated by \texttt{Group~I} at the same $36$\,GiB memory budget. \texttt{O(3)-Lebedev} (\texttt{G} and \texttt{I}) thus occupies the Pareto frontier jointly balancing interlayer accuracy, SOC fidelity, memory footprint and wall-clock throughput.

\subsection*{Out-of-distribution committee uncertainty calibration across relaxed moir\'e supercells}

\begin{figure}[!tbp]
  {\centering\includegraphics[width=\textwidth]{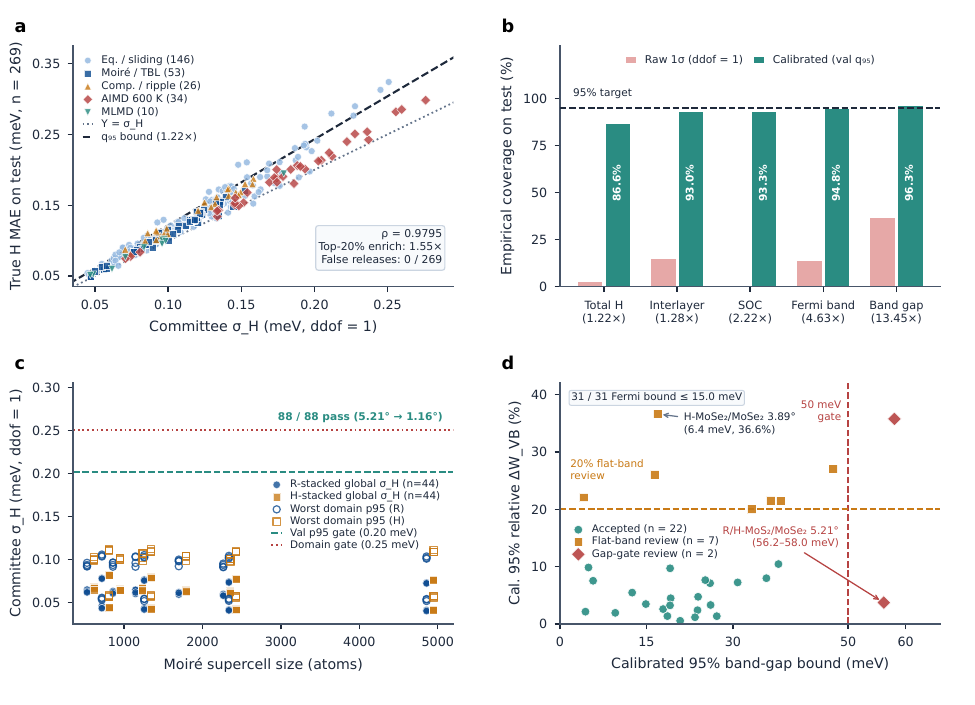}\par}
  \figcap{5}{Out-of-sample committee uncertainty calibration and 88-supercell moir\'e audit.}
  \label{fig:5}
  {\small\setstretch{1.06}\noindent\textbf{a}, Parity comparison of true total $H$ MAE against unbiased three-seed committee standard deviation ($\sigma_H$, $\mathrm{ddof} = 1$) across the sealed $n = 269$ test set grouped by structural regime. Dashed line shows the validation-frozen $q = 0.95$ bound ($1.2155\,\sigma_H$; Spearman $\rho = 0.9795$, zero false releases below the $1.0$\,meV gate). \textbf{b}, Empirical coverage on test ($n = 269$; $n = 242$ for interlayer) comparing raw $1\sigma$ intervals against validation-calibrated $q_{95}$ intervals (scaling factors beneath labels). \textbf{c}, Global mean $\sigma_H$ (filled) and worst local stacking-domain $p_{95}$ (open) across all 88 relaxed moir\'e supercells ($5.21^\circ \to 1.16^\circ$, $573 \to 4{,}902$ atoms; 44 R- and 44 H-stacked) relative to frozen global ($0.20$\,meV) and domain ($0.25$\,meV) gates; all 88 pass. \textbf{d}, Decision plane for all 31 four-valley ($\Gamma/M/K/Q$) degenerate first-order perturbative band-UQ anchors plotting calibrated 95\% band-gap bound ($50$\,meV gate dashed) against relative valence-bandwidth bound ($20\%$ flat-band review line dashed): 22 accepted (circles), 7 flat-band reviews (squares) and 2 gap-gate flags on symmetric $5.21^\circ$ R/H-MoS$_2$/MoSe$_2$ (diamonds). All 31 clear the $25$\,meV Fermi-window tolerance ($\le 14.97$\,meV).\par}
\end{figure}

Deploying a neural Hamiltonian to unlabelled moir\'e supercells up to $4{,}902$ atoms requires reliable, leak-free uncertainty quantification (UQ). Using the three adopted two-stage \texttt{O(3)-Universal-XL} members (\texttt{s137}, \texttt{s271}, \texttt{s409}), we computed unbiased inter-member standard deviations ($\mathrm{ddof} = 1$), fitted $q = 0.95$ conformal quantile scaling factors ($c_{95}$) exclusively on the frozen $n = 227$ validation set, and evaluated them read-only on the sealed $n = 269$ test set and $88$ relaxed moir\'e supercells ($5.21^\circ \to 1.16^\circ$, $573 \to 4{,}902$ atoms; Fig.~\ref{fig:5} and Extended Data Table~3).

On the sealed test set, real-space matrix uncertainty showed exceptional rank ordering: Spearman correlations reached $\rho = 0.9795$ for total $H$, $0.9670$ for interlayer coupling ($n = 242$ bilayer samples) and $0.8426$ for SOC, with $1.40\text{--}1.55\times$ error enrichment in the top-20\% highest-uncertainty structures (Fig.~\ref{fig:5}a). Raw $1\sigma$ intervals severely under-covered true errors ($0.0\text{--}36.8\%$); applying validation-frozen scaling ($c_{95} = 1.2155$ for total $H$, $1.2769$ interlayer, $2.2183$ SOC, $4.6280$ Fermi band and $13.4517$ direct gap) lifted empirical test coverage to $86.6\%$, $93.0\%$, $93.3\%$, $94.8\%$ and $96.3\%$, respectively (Fig.~\ref{fig:5}b). All 36 test cases exceeding $1.2155\,\sigma_H$ stayed strictly inside the safe absolute-error regime ($\text{MAE} \le 0.21$\,meV), and zero false releases occurred under the $1.0$\,meV matrix or $25$/$50$\,meV spectral tolerances. Notably, spectral-error rank correlation was markedly weaker ($\rho = 0.4630$ for Fermi band, $0.2156$ for direct gap), and one validation molecular-dynamics sample exhibited low global $\sigma_H = 0.1731$\,meV alongside a $70.85$\,meV gap error (correctly flagged by $\sigma_{\mathrm{gap}} = 6.37$\,meV $> 3.72$\,meV), demonstrating that global real-space $\sigma_H$ alone cannot substitute for direct spectral uncertainty gating.

Across all $88$ relaxed moir\'e supercells $\le 4{,}902$ atoms ($44$ R, $44$ H; Fig.~\ref{fig:5}c and Supplementary Table~3; 12 larger $0.987^\circ$ $20{,}202$-atom homobilayers lie outside single-GPU 80\,GB sharding), every structure passed both global ($\sigma_H \le 0.2019$\,meV) and worst local stacking-domain ($\sigma_{\mathrm{dom,p95}} \le 0.1118 \le 0.25$\,meV) frozen gates. Global mean $\sigma_H$ stayed flat across an 8.5-fold atom-count expansion ($0.0399\text{--}0.0826$\,meV, overall mean $0.0611$\,meV; $1.16^\circ$ mean $0.0605$ vs $4^\circ\text{--}5^\circ$ mean $0.0622$\,meV; H-stacked $0.0622$ vs R-stacked $0.0599$\,meV). Four-valley ($\Gamma, M, K, Q$) complex128 perturbative band UQ on $31$ anchors—covering all $11$ candidates with single-seed $W_{\mathrm{VB}} < 20$\,meV (Fig.~\ref{fig:5}d and Supplementary Table~4)—cleared every Fermi-window tolerance (calibrated 95\% bounds $4.04\text{--}14.97$\,meV). Automated multi-channel gating returned $79$ accepted, $7$ flat-band reviews ($\Delta W_{\mathrm{VB},95}/W_{\mathrm{VB}} > 20\%$, reaching $36.6\%$ in $3.89^\circ$ and $26.0\%$ in $5.09^\circ$ H-MoSe$_2$/MoSe$_2$) and $2$ conservative gap-gate flags on symmetric $5.21^\circ$ R/H-MoS$_2$/MoSe$_2$ ($58.03$ and $56.20$\,meV $> 50$\,meV despite low $\sigma_H = 0.0629$ and $0.0661$\,meV), confirming that spectral gating detects band-gap sensitivity missed by global $\sigma_H$.

\subsection*{Inertia-certified electronic structure across nine experimentally benchmarked interfaces}

\begin{figure}[!tbp]
  {\centering\includegraphics[width=\textwidth]{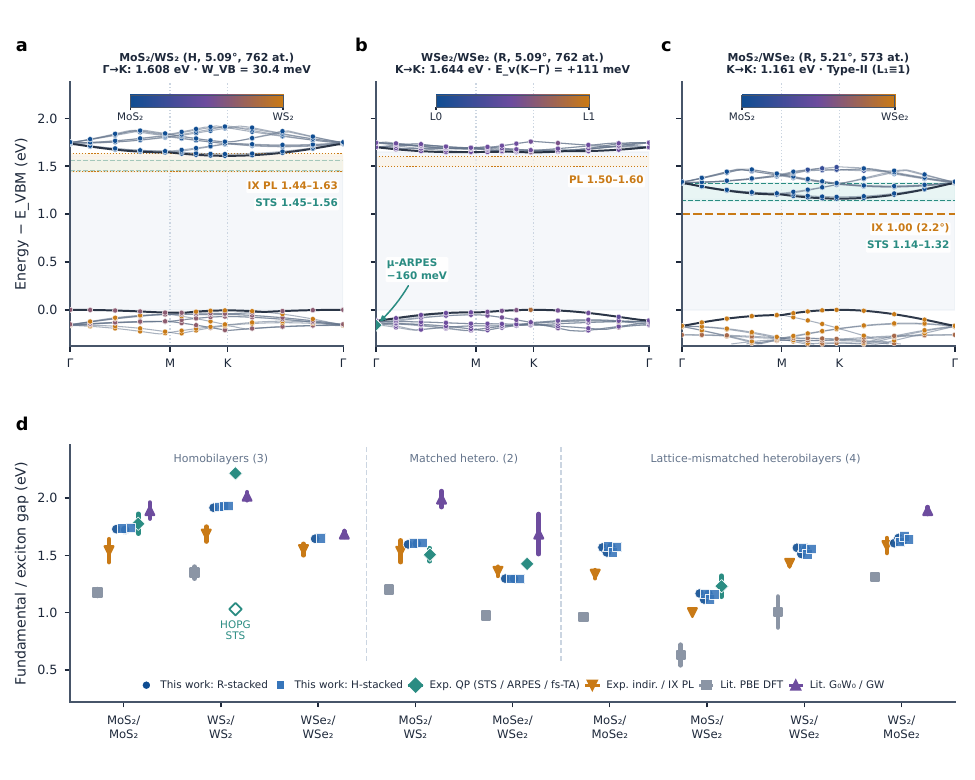}\par}
  \figcap{6}{Unified moir\'e minibands and nine-interface experimental benchmark ($n = 43$).}
  \label{fig:6}
  {\small\setstretch{1.06}\noindent\textbf{a}--\textbf{c}, Representative 60-$\mathbf{k}$-point \textsc{hse06}+SOC layer-projected miniband dispersions ($E - E_{\mathrm{VBM}}$; inset colour bars) for the three physical archetypes with verified experimental references overlaid: \textbf{a}, $\Gamma$-hybridized H-MoS$_2$/WS$_2$ ($5.09^\circ$, $762$ atoms, $1.608$\,eV, $W_{\mathrm{VB}}=30.4$\,meV) versus quartz STS\cite{Hill2016} and deconvolved IX PL\cite{Okada2018}; \textbf{b}, SOC-locked R-WSe$_2$/WSe$_2$ ($5.09^\circ$, $762$ atoms, $1.644$\,eV, $E_v(K-\Gamma)=+111$\,meV) versus $5.3^\circ$ $\mu$-ARPES\cite{Pei2023} and indirect PL\cite{Scuri2020,Merkl2020}; \textbf{c}, unfolded Type-II R-MoS$_2$/WSe$_2$ ($5.21^\circ$, $573$ atoms, $L_1=91\equiv 1 \pmod 3$, $1.161$\,eV) versus STS\cite{Zhang2017SciAdv,Pan2018,Chiu2015} and $2.2^\circ$ IX PL\cite{Karni2022}. \textbf{d}, Fundamental band gaps across all $43$ inertia-certified relaxed moir\'e bilayers ($2.88^\circ\text{--}5.21^\circ$; R-stacked circles, H-stacked squares) spanning the nine experimentally benchmarked TMD interfaces versus primary-verified literature PBE DFT, $G_0W_0$/$GW$, experimental QP (STS, $\mu$-ARPES and fs-TA; open diamond marks HOPG-screened WS$_2$ STS\cite{Molino2023}) and experimental indirect/interlayer exciton PL (citations in Extended Data Table~4; all nine unfolded 60-$\mathbf{k}$-point dispersions appear in Extended Data Fig.~\ref{edfig:2}). Four unbenchmarked MoSe$_2$/MoSe$_2$ predictions lacking experimental fundamental or interlayer gap references are retained locally and excluded.\par}
\end{figure}

Combining \texttt{EquiformerV3-vdW} relaxation, \texttt{O(3)-Universal-XL} Hamiltonians and a windowed GPU generalized eigensolver with Sylvester inertia certification (eliminating $>85$\,GB out-of-memory stalls on $9{,}576$-dimensional matrices and accelerating CUDA eigensolves $1.83\text{--}4.15\times$; Supplementary Note~3), we unified all $43$ completed inertia-certified relaxed moir\'e bilayers ($2.88^\circ\text{--}5.21^\circ$, $573\text{--}2{,}382$ atoms, dimensions up to $139{,}744$) spanning the nine TMD interfaces with verified experimental quasiparticle (\textsc{sts}, \textsc{arpes} or fs-TA) or indirect/interlayer exciton (\textsc{pl}) benchmarks (Fig.~\ref{fig:6}, Extended Data Fig.~\ref{edfig:2} and Extended Data Table~4). Four additional MoSe$_2$/MoSe$_2$ predictions lacking experimental fundamental or interlayer gap references are retained locally and excluded from the experimental comparison. Figure~\ref{fig:6}a--c contrasts representative 60-$\mathbf{k}$-point layer-projected minibands across the three physical archetypes—$\Gamma$-hybridized MoS$_2$/WS$_2$ ($1.608$\,eV, $W_{\mathrm{VB}}=30.4$\,meV), SOC-locked WSe$_2$/WSe$_2$ ($1.644$\,eV, $E_v(K-\Gamma)=+111$\,meV vs $+160$\,meV $\mu$-ARPES\cite{Pei2023}) and Type-II MoS$_2$/WSe$_2$ ($1.161$\,eV)—with all nine unfolded dispersions displayed together in Extended Data Fig.~\ref{edfig:2}a--i.

Across all $24$ lattice-mismatched heterobilayers, $L_i \bmod 3$ unfolding resolves apparent supercell transitions without altering layer weights (Supplementary Note~4): $573$-atom supercells ($L_1=91\equiv 1 \pmod 3$) preserve $K\to K$, whereas $903$- and $1{,}191$-atom supercells ($L_1=144, 189\equiv 0 \pmod 3$) fold monolayer $K$ valleys to $\Gamma_{\mathrm{M}}$ ($\Delta E_{\mathrm{dir-ind}}=42.5\text{--}65.2$\,meV in $903$-atom Type-II cells; $99.4\%$ selenide VBM except $3.00^\circ$ R-MoS$_2$/MoSe$_2$ at $66.0\%$ hybridization). Across the nine benchmarked interfaces (Fig.~\ref{fig:6}d), our \textsc{hse06}+SOC gaps correct the ${\sim}0.4\text{--}0.6$\,eV underestimation of PBE DFT and align consistently with experiment\cite{He2014GW,Amin2015,Kang2013APL,vanderZande2014,Huang2014,Liu2014MoS2,ResendizVazquez2026,Tilak2023,Yan2019,Gao2026WS2,Zheng2023,Molino2023,Pei2023,Merkl2020,Scuri2020,Hill2016,Okada2018,Heo2015,Kiemle2020,Graham2024,Nayak2017,Palekar2023,Zhang2018MoS2MoSe2,Naito2023,Alexeev2024,Zhang2017SciAdv,Pan2018,Chiu2015,Karni2022,Jin2019,Yuan2020,Stansbury2021,Li2021NatMater,Alexeev2019,Zhang2020WS2MoSe2,Guo2025NatCommun}: MoS$_2$/MoS$_2$ ($1.722\text{--}1.739$\,eV) sits within graphite STS ($1.69\text{--}1.86$\,eV)\cite{ResendizVazquez2026} and above $5^\circ$ indirect PL ($1.623$\,eV)\cite{Liu2014MoS2}; WS$_2$/WS$_2$ ($1.915\text{--}1.930$\,eV) lies between indirect PL ($1.62\text{--}1.75$\,eV)\cite{Yan2019} and bare fs-TA ($2.215$\,eV)\cite{Gao2026WS2}; MoS$_2$/WS$_2$ ($1.595\text{--}1.608$\,eV) matches STS ($1.45\text{--}1.56$\,eV)\cite{Hill2016} and IX PL ($1.44\text{--}1.63$\,eV)\cite{Okada2018}; MoS$_2$/WSe$_2$ ($1.114\text{--}1.167$\,eV) matches STS ($1.14\text{--}1.32$\,eV)\cite{Zhang2017SciAdv,Pan2018,Chiu2015} and $2.2^\circ$ IX PL ($1.00$\,eV)\cite{Karni2022}; and only pure-selenide MoSe$_2$/WSe$_2$ ($1.295\text{--}1.296$\,eV) lies ${\sim}0.13$\,eV below gated $\mu$-ARPES ($1.42\text{--}1.43$\,eV)\cite{Graham2024}, reflecting fixed exact-exchange mixing ($\alpha=0.25$) in our reference protocol.

\section*{Discussion}

A central lesson of this study is that under diffuse numerical atomic orbitals ($\kappa(S) > 3\times 10^4$), real-space matrix regression accuracy and generalized-eigenvalue spectral fidelity cease to be equivalent objectives. Even sub-millielectronvolt Hamiltonian residuals can project onto near-singular overlap directions during $S^{-1/2}$ whitening, injecting spurious states across the Fermi level. Coupling a physics-controlled van der Waals force field with \textbf{Real-Space Multi-Block Pretraining} (\textbf{S1}), \textbf{Canonical Overlap Truncation} ($\varepsilon_S = 5\times 10^{-3}$), \textbf{Bloch Spectral Fine-Tuning} (\textbf{S2}) and the \textbf{Sylvester Inertia Barrier} resolves this mismatch end to end, uniting atomic relaxation, spectral stability and memory-efficient spinor representation inside one validated pipeline.

Our controlled 13-group comparison clarifies why global-frame quadrature occupies a favourable mechanistic niche relative to prior equivariant Hamiltonian paradigms. Compact-basis studies established strong accuracy with $O(3)$ tensor-product networks (\texttt{DeepH-E3}\cite{Gong2023DeepHE3}) and bond-aligned local-coordinate transformers (\texttt{DeepH-2}\cite{Wang2024DeepH2}, reporting sub-$0.1$\,meV errors on monolayer and bilayer graphene and MoS$_2$ and lowering \texttt{DeepH-UMM} from $1.221$ to $0.925$\,meV). Under four-element \texttt{8 Bohr TZDP} \textsc{hse06}+SOC, however, per-edge local-frame $SO(2)$ rotation simplifies two-body contractions yet introduces a sharp trade-off between off-axis multi-centre interlayer hybridization and intra-atomic SOC phase fidelity: \texttt{DeepH-2-repro-XL96} minimized total $H$ MAE yet sacrificed SOC and gap accuracy, whereas zero-confounder \texttt{SO(2)-Universal-XL96} excelled at SOC and small-cell gaps at the cost of substantially higher interlayer error and slower large-graph steps. Evaluating a single shared \textbf{Lebedev Tensor Product} per edge in a global $O(3)$ frame avoids both dense intermediate Wigner-$3j$ memory bottlenecks and sequential frame rotations, combining even-parity pointwise products and odd-parity surface-curl couplings uniformly across all angular channels. Analogously, unlike general-purpose foundation potentials\cite{Batatia2024MACEMP0,Yang2024MatterSim,Park2024SevenNet}, pairing the \textbf{Periodic C6 Dispersion Head}, \textbf{ZBL Repulsion Bridge} and \textbf{Layer-COM \& Stacking Loss} directly constrains the weak sub-millielectronvolt sliding corrugations driving moir\'e reconstruction.

Comparing our $43$ relaxed moir\'e predictions against multi-probe experiments further clarifies the physical regime captured here. Coupling \texttt{vdW-DF-cx} relaxation with relativistic \textsc{hse06}+SOC reproduces both $\Gamma$-valley flattening in sulfide bilayers (WS$_2$/WS$_2$ $W_{\mathrm{VB}}$ narrowing from $41.7\text{--}45.6$ to $11.1$\,meV across $5.09^\circ \to 2.88^\circ$) and SOC-locked $K$-valley maxima in W/Se bilayers ($E_v(K-\Gamma) = +78$ to $+130$\,meV), matching ARPES valley orderings misordered by rigid or semi-local models. Free-standing quasiparticle gaps agree directly with weakly screened STS, exceed indirect and interlayer exciton PL peaks by $0.10\text{--}0.28$\,eV consistent with two-dimensional exciton binding energies, and remain well above HOPG-supported WS$_2$/WS$_2$ STS ($1.03$\,eV vs $2.215$\,eV bare fs-TA) owing to metallic image-charge screening. Finally, resolving $L_i \equiv 0 \pmod 3$ folding via layer weights maps apparent $\Gamma$ supercell transitions back onto the unfolded $K$-valley physics observed spectroscopically.

Three concrete boundaries define where our current evidence remains bounded. First, because converged 120-epoch Stage~1 \texttt{O(3)-Universal-XL} matched Stage~2 gap error on the 20 small equilibrium validation cells once $\varepsilon_S = 5\times 10^{-3}$ was enabled, the $18.1\times$ blind-test reduction over \texttt{S1-M-SK} reflects the combined stabilization recipe rather than Stage~2 alone; likewise, online band metrics in the 13-group benchmark cover only those 20 small cells ($207/227$ unevaluated online). Full 227-structure spectral audits and isolated loss-term ablations (\textbf{Fermi-Weighted Eigenvalue Loss}, \textbf{Degenerate Subspace Alignment} and \textbf{Sylvester Inertia Barrier}) are required to separate each term's exact contribution on strongly distorted supercells. Second, while calibrated matrix uncertainty tracks true error closely ($\rho = 0.9795$), gap ranking is weaker ($\rho = 0.2156$), two symmetric $5.21^\circ$ R/H-MoS$_2$/MoSe$_2$ bilayers exceed the conservative $50$\,meV gap gate ($58.03$ and $56.20$\,meV) despite low $\sigma_H$, and ultra-flat bands below $20$\,meV reach up to $36.6\%$ relative bandwidth uncertainty ($3.89^\circ$ H-MoSe$_2$/MoSe$_2$); high-stakes flat-band rankings therefore require multi-seed averaging, four-valley perturbative checks or targeted DFT verification. Third, the ${\sim}0.13$\,eV offset on MoSe$_2$/WSe$_2$ relative to gated $\mu$-ARPES stems from fixed exact-exchange mixing ($\alpha = 0.25$) rather than regression error, motivating dielectric-tuned hybrid or $GW$ scissor calibration.

Two targeted extensions directly address these boundaries. Cross-functional transfer learning from inexpensive \textsc{pbe}+SOC databases to \textsc{hse06}+SOC, alongside multilayer (1--4L) expansion and external multi-element spinor benchmarks\cite{Zhong2026UniHamGNN}, will quantify how far hybrid-functional DFT requirements can be compressed while retaining spectral stability. In parallel, pairing distributed streaming eigensolvers with the committee uncertainty gates established here enables systematic $5^\circ \to 1^\circ$ reconstructed moir\'e phase diagrams, valley Chern number phase boundaries and interlayer exciton interaction maps across larger supercells.

In conclusion, this study moves hybrid-functional moir\'e electronic-structure modelling from uncalibrated rigid-lattice real-space regression to inertia-certified, dual real-space and spectral uncertainty-gated quasiparticle minibands across relaxed supercells reaching $139{,}744$ spinor dimensions. Because overlap ill-conditioning and multi-centre relativistic couplings are generic to diffuse atomic-orbital and Gaussian bases, the combination of analytical physical priors, quadrature-projected $O(3)$ message passing and two-stage spectral stabilization provides a transferable blueprint beyond TMDs—directly applicable to twisted graphenes, magnetic van der Waals heterostructures, defective semiconductor interfaces and emerging universal hybrid-functional Hamiltonian models.

\FloatBarrier
\section*{Methods}

\textbf{First-principles reference protocols and family-disjoint dataset construction.}
All force-field reference calculations were performed in VASP\cite{Kresse1996VASP} using the non-local \texttt{vdW-DF-cx} functional\cite{Berland2014vdWDFcx} with plane-wave cutoff $390$\,eV and two-dimensional slab periodic boundary conditions (in-plane periodic, out-of-plane vacuum). The single-material ablation benchmark (\texttt{MoS2-FF-Ablation}) comprises $2{,}236$ frames ($1{,}765$ train, $245$ validation including rigid bilayer separation scans over $d_z \in [5.5, 15.0]$\,\AA, and $226$ blind test stratified into monolayer covalent [77], equilibrium bilayer supercells [31], anisotropic rippled bilayers [82] and short-range compression [36]). The four-element force-field dataset (\texttt{TMD-2L-FF}) spans all 14 monolayer and bilayer systems of MoS$_2$, WS$_2$, MoSe$_2$ and WSe$_2$ ($19{,}775$ frames across $348$ structural families: $15{,}700$ train, $2{,}060$ validation and $2{,}015$ test; $49{,}074$ test atoms and $40$ stacking families).

Electronic Hamiltonian and overlap references were computed with ABACUS~3.10.1\cite{Chen2010ABACUS} using the screened hybrid functional \textsc{hse06}\cite{Heyd2003HSE} with LRI exact exchange\cite{Lin2020ABACUSLRI}, non-magnetic full-relativistic SOC (four-component spinor mode), PseudoDojo-NC-FR norm-conserving pseudopotentials\cite{vanSetten2018PseudoDojo} and diffuse \texttt{8 Bohr TZDP} numerical atomic orbitals (spatial orbitals per atom: Mo 44, W 44, Se 41, S 22; spinor dimensions 88, 88, 82 and 44). All energy levels were aligned to the far-field vacuum electrostatic potential via $H' = H - \mu_{\mathrm{vac}} S$ to eliminate out-of-plane dipole offsets in heterobilayers. Weak one-sided LRI tail blocks beyond the overlap support ($< 0.1$\,meV) were symmetrized via bounded Hermitian projection with tolerance $10^{-3}$\,eV. The enriched \texttt{TMD-2L-HSE-SOC} dataset comprises $1{,}882$ structures across $287$ structural families (Extended Data Fig.~\ref{edfig:1}a,b): $1{,}386$ training (base $1{,}186$ plus $200$ targeted hard non-equilibrium structures from $37$ families: $60$ interlayer compressions, $87$ out-of-plane ripple/in-plane shear and $53$ thermal frames at $400\text{--}650$\,K), $227$ frozen validation ($35$ families; $5{,}203{,}951{,}264$ valid Pauli entries) and $269$ sealed blind test ($54$ families; $6{,}632{,}047{,}672$ valid Pauli entries: $146$ equilibrium/relaxation/sliding, $53$ moir\'e/vernier/twisted, $26$ compression/ripple/strain, $34$ \textsc{aimd} 600\,K and $10$ \textsc{mlmd}). All dataset splits enforced strict family-level disjointness so no structural family or trajectory crossed between train, validation and test.

\textbf{Physics-controlled equivariant force-field architecture and training.}
Force fields used the conservative \textbf{EquiformerV3 Trunk} ($F = -\nabla_{\mathbf{r}} E$, backbone cutoff $r_{\max} = 6.0$\,\AA, full neighbour lists without artificial degree capping) augmented with (i) the short-range Ziegler--Biersack--Littmark \textbf{ZBL Repulsion Bridge}\cite{Ziegler1985ZBL} (switch window $[0.26, 0.80]$) and (ii) the \textbf{Periodic C6 Dispersion Head} self-consistently refitted under the full periodic neighbour kernel on $52$ bilayer tail records ($d = 10\text{--}15$\,\AA) with smooth switch window $[4.5, 6.0, 10.0, 12.0]$\,\AA. For the 35-run \texttt{MoS2-FF-Ablation} study, models were trained in strict FP32 (TF32 disabled, FP64 node-energy reduction) for 500 epochs (seed 2026, AdamW $\mathrm{lr}=4\times 10^{-4}$, cosine decay to $4\times 10^{-6}$, Huber $\delta=0.01$, energy:force:stress weights $10:5:0.1$). Checkpoint promotion relied solely on a validation composite score ($1.0\,\mathrm{MAE}_{E} + 1.0\,\mathrm{MAE}_{F} + 1.5\,\mathrm{MAE}_{\mathrm{PES}} + 1.5\,\mathrm{MAE}_{\mathrm{tail}} + 20.0\,\mathrm{MAE}_{S}$) and the unlabelled $0.60$\,\AA\ collision probe (requiring barrier $> +15$\,eV and minimum outward force $> +1.0$\,eV\,\AA$^{-1}$ for $d \le 1.55$\,\AA). The four-element \texttt{EquiformerV3-vdW} model scaled capacity to \texttt{L} ($3.12\text{M}$ parameters, seed 2056) and added the \textbf{Layer-COM \& Stacking Loss} (area-normalized layer-COM net-force weight $2.0$ and within-family relative stacking-energy weight $5.0$).

\textbf{Equivariant spinor Hamiltonian representations and Lebedev quadrature tensor products.}
Spin--orbit Hamiltonians are represented in the four-channel real Pauli basis $[H_0^{\mathrm{re}}, H_y^{\mathrm{im}}, H_z^{\mathrm{im}}, H_x^{\mathrm{im}}]$ using a common orbital shell template (\texttt{[0,0,0,0,0,0,1,1,1,2,2,2,3,3]}). \texttt{O(3)-Universal} operates in pure PyTorch with precompiled fused Wigner-$3j$ Clebsch--Gordan contractions over $l_{\max} = 6$, incorporates analytical \textbf{SK \& Onsite Priors}\cite{SlaterKoster1954}, and embeds reference overlap matrix blocks $S_{ij}$ via the \textbf{Dual-Parity Overlap Embedding}. \texttt{O(3)-Lebedev} (Fig.~\ref{fig:1}a,b) replaces dense Clebsch--Gordan contractions with the 110-point order-17 \textbf{Lebedev Tensor Product}, cutting peak activation memory by $41.8\%$ at full $9.0$\,\AA\ cutoff (\texttt{Group~G}) without losing accuracy. In \texttt{Group~I}, edges are split into two radial tiers ($8.0/9.0$\,\AA) with gradient activation checkpointing triggered on graphs exceeding $8{,}000$ edges, reducing peak memory on the largest training supercell to $20.01$\,GiB.

\textbf{Two-stage real-space to Bloch spectral training and Sylvester inertia barrier.}
In \textbf{Real-Space Multi-Block Pretraining} (\textbf{S1}), \texttt{O(3)-Universal-XL} trains for 120 epochs ($\mathrm{lr} = 6\times 10^{-4}$, 10-epoch linear warmup, cosine decay) on multi-block real-space Pauli matrices with per-graph $\mu S_{ij}$ gauge alignment, block weights (onsite $1.0$, intralayer $1.5$, adjacent interlayer $4.0$, far interlayer $2.0$) and SOC channel weight $2.5$. In \textbf{Bloch Spectral Fine-Tuning} (\textbf{S2}), the best \textbf{S1} checkpoint is fine-tuned for 35 epochs ($\mathrm{lr} = 1.5\times 10^{-5}$, 4-epoch warmup) directly against precomputed Bloch matrices $H(\mathbf{k}), S(\mathbf{k})$ using a composite loss combining real-space Pauli loss, the \textbf{Fermi-Weighted Eigenvalue Loss} (weight $0.1$), \textbf{Degenerate Subspace Alignment} (weight $0.01$) and the $E_{\mathrm{F}}$-normalized \textbf{Sylvester Inertia Barrier} (weight $0.002$) formulated under \textbf{Canonical Overlap Truncation}:
\begin{equation}
  S(\mathbf{k}) = U \Lambda U^\dagger, \qquad
  C = U_{\lambda > \varepsilon_S} \Lambda_{\lambda > \varepsilon_S}^{-1/2}, \qquad
  \tilde{H}(\mathbf{k}) = C^\dagger H(\mathbf{k}) C,
\end{equation}
with $\varepsilon_S = 5\times 10^{-3}$. By penalizing norm-normalized off-diagonal and low-lying leakage of high-energy near-redundant modes relative to the Fermi level via Sylvester's law of inertia, the barrier suppresses spurious band crossings without diluting gradients by the supercell dimension $N^2$.

\textbf{Controlled 13-group architectural benchmark protocol.}
All 13 groups (\texttt{Groups~B--N}) were trained single-stage on identical NVIDIA H800 80\,GB GPUs with fixed seed $409$, 120 epochs, strict FP32 (TF32 disabled) and TorchInductor compilation (zero graph breaks). \texttt{DeepH-E3-repro} (\texttt{Groups~J, K}) reproduces the $O(3)$ tensor-product message-passing design without $H_0$ prior or $S_{ij}$ inputs; \texttt{DeepH-2-repro} (\texttt{Groups~L, M}) reproduces the bond-aligned local-coordinate $SO(2)$ transformer design without $H_0$ prior or $S_{ij}$; and \texttt{SO(2)-Universal} (\texttt{Group~N}) retains the identical $H_0$ prior and $S_{ij}$ inputs as \texttt{O(3)-Universal} to provide a zero-confounder $O(3)$ versus $SO(2)$ test. Per-checkpoint evaluation used eager FP32 ($\varepsilon_S = 5\times 10^{-3}$) over all $227$ validation structures for real-space matrix channels and the predefined $n = 20$ small-cell reference subset ($15$ high-symmetry $\mathbf{k}$ points per cell) for online VBM/CBM/gap metrics ($n = 13$ isolated spin-polarized pairs for $K$-SOC).

\textbf{Committee uncertainty calibration and four-valley degenerate perturbation.}
Ensemble disagreement across the three adopted seeds ($137, 271, 409$) was computed as the unbiased sample standard deviation ($\mathrm{ddof} = 1$; outputs from internal $\mathrm{ddof}=0$ helpers were scaled by $\sqrt{3/2}$). For each channel $m$, conformal quantile scale factors $c_{95,m}$ were fitted exclusively on the $n = 227$ validation set at target quantile $q = 0.95$, yielding frozen acceptance gates $\tau_m / c_{95,m}$ from adoption tolerances ($\tau_H = 1.0$\,meV, $\tau_{\mathrm{band}} = 25.0$\,meV, $\tau_{\mathrm{gap}} = 50.0$\,meV). Test structures ($n = 269$) and all $88$ relaxed moir\'e supercells $\le 4{,}902$ atoms ($5.21^\circ \to 1.16^\circ$, $573 \to 4{,}902$ atoms; $12$ $0.987^\circ$ $20{,}202$-atom homobilayers excluded from single-GPU 80\,GB sharding) were evaluated strictly read-only. Local stacking-domain $\sigma_H$ was aggregated across eight geometric domains (\texttt{AA}, \texttt{AA'}, \texttt{AB'}, \texttt{A'B}, \texttt{MX}, \texttt{XM}, saddle-point wall and transition). For $31$ moir\'e anchors (covering all $25$ initial benchmark supercells and all $11$ candidates with single-seed $W_{\mathrm{VB}} < 20$\,meV), frontier band-energy and bandwidth uncertainties were propagated at $\Gamma\,(0,0,0)$, $M\,(0.5,0,0)$, $K\,(1/3,1/3,0)$ and $Q\,(1/6,1/6,0)$ via complex double-precision (\texttt{complex128}) degenerate first-order perturbation theory.

\textbf{Windowed GPU Bloch solver and moir\'e valley-folding disambiguation.}
Large-supercell band structures ($573\text{--}2{,}382$ atoms, spinor matrix dimensions up to $139{,}744$) were computed along 60-point $\Gamma$--M--K--$\Gamma$ paths and $6\times 6\times 1$ Brillouin-zone meshes using a streaming windowed GPU generalized eigensolver (cuSOLVER / distributed \texttt{cuDSS}) certified by Sylvester inertia counts and occupied-band index verification. Layer weights were evaluated on 12-point paths to determine Type-I/II or hybridized band alignments. For commensurate lattice-mismatched bilayers with $(L_0, L_1)$ primitive unit cells in the bottom and top layers, monolayer $K$ valleys fold to supercell $\Gamma$ whenever $L_i \equiv 0 \pmod 3$ and map to supercell $K/K'$ otherwise; physical direct versus indirect gap nature was therefore assigned jointly from layer weights and $L_i \bmod 3$ equivalence.

\textbf{Statistical reporting.}
Independent evaluation units are crystal structures (frames for force fields; periodic configurations for Hamiltonians). All reported errors are mean absolute errors (MAE) across unweighted valid matrix entries (Hamiltonians) or per-structure averages (bands and gaps), unless explicitly noted as weighted training objectives. Committee variability reports unbiased sample standard deviation ($\mathrm{ddof}=1$, $n = 3$ seeds). Rank correlations report Spearman's $\rho$. Exact counts ($n$), splits and variability definitions appear in each figure legend and Extended Data Table.

\section*{Data availability}
Summary benchmark tables, family-disjoint split counts, 13-group architectural ablation results, committee uncertainty calibration statistics and 43-structure nine-interface moir\'e band-gap benchmarks supporting the findings of this study are provided in the manuscript, Extended Data Tables~1--4 and the companion Supplementary Information. Complete first-principles reference datasets (\texttt{TMD-2L-FF}, \texttt{MoS2-FF-Ablation} and \texttt{TMD-2L-HSE-SOC}), relaxed moir\'e coordinates, trained model checkpoints and machine-readable source-data bundles will be deposited in a persistent public repository with a citable DOI upon formal peer-reviewed publication.

\section*{Code availability}
Training, spectral fine-tuning, Lebedev quadrature tensor-product, uncertainty-calibration and windowed GPU Bloch-solver source code, together with configuration manifests and evaluation scripts used to generate all figures and tables, will be released under an open-source licence in a persistent public repository upon formal peer-reviewed publication.

\bibliographystyle{unsrt}
{\small\setstretch{1.01}\setlength{\bibsep}{0.1pt}\bibliography{references}}

\section*{Competing interests}
The authors disclose six pending Chinese patent applications related to the methods described in this study.

\clearpage
\noindent{\color{rulegray}\hrule height 0.8pt}
\vspace{1pt}
{\large\bfseries\sffamily Extended Data\par}
\vspace{4pt}

\noindent\begin{minipage}{\textwidth}
  \refstepcounter{edfigure}\label{edfig:1}
  {\centering\includegraphics[width=0.75\textwidth]{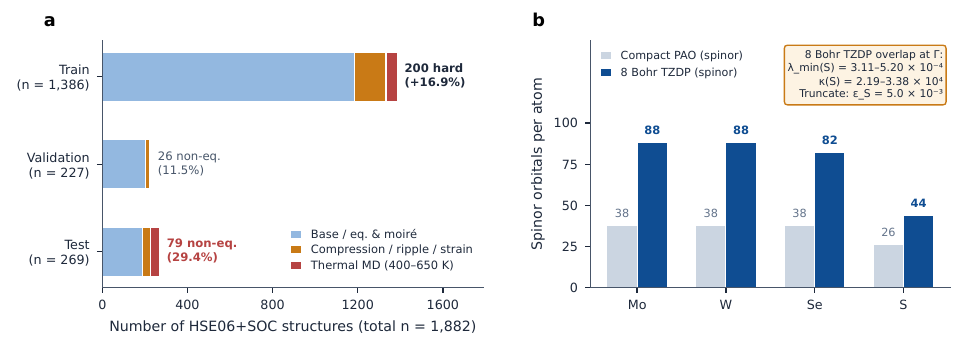}\par}
  \vspace{-1pt}
  \edfigcap{1}{Family-disjoint \texttt{TMD-2L-HSE-SOC} split composition and diffuse spinor basis conditioning.}
  {\scriptsize\setstretch{1.02}\noindent\textbf{a}, Split composition of the \texttt{TMD-2L-HSE-SOC} dataset ($n = 1{,}882$ structures, 287 structural families): training ($n = 1{,}386$, including 200 targeted non-equilibrium structures: 60 interlayer compressions, 87 ripple/shear and 53 thermal molecular-dynamics frames at 400--650\,K), frozen validation ($n = 227$, 11.5\% non-equilibrium) and sealed blind test ($n = 269$, 29.4\% non-equilibrium including 34 \textsc{aimd} 600\,K frames and 53 moir\'e/vernier/twisted supercells). \textbf{b}, Spinor basis dimension per atom comparing compact numerical atomic orbitals (PAO) with diffuse ABACUS \texttt{8 Bohr TZDP} orbitals (88 for Mo/W, 82 for Se, 44 for S). Boxed inset summarizes measured $\Gamma$-point overlap conditioning ($\lambda_{\min}(S) = 3.11\text{--}5.20\times 10^{-4}$, $\kappa(S) = 2.19\text{--}3.38\times 10^{4}$) relative to the adopted truncation threshold $\varepsilon_S = 5.0\times 10^{-3}$. No test structures were used in training, architecture selection or uncertainty calibration.\par}
\end{minipage}\par\vspace{6pt}

\noindent\begin{minipage}{\textwidth}
  \refstepcounter{edfigure}\label{edfig:2}
  {\centering\includegraphics[width=0.86\textwidth]{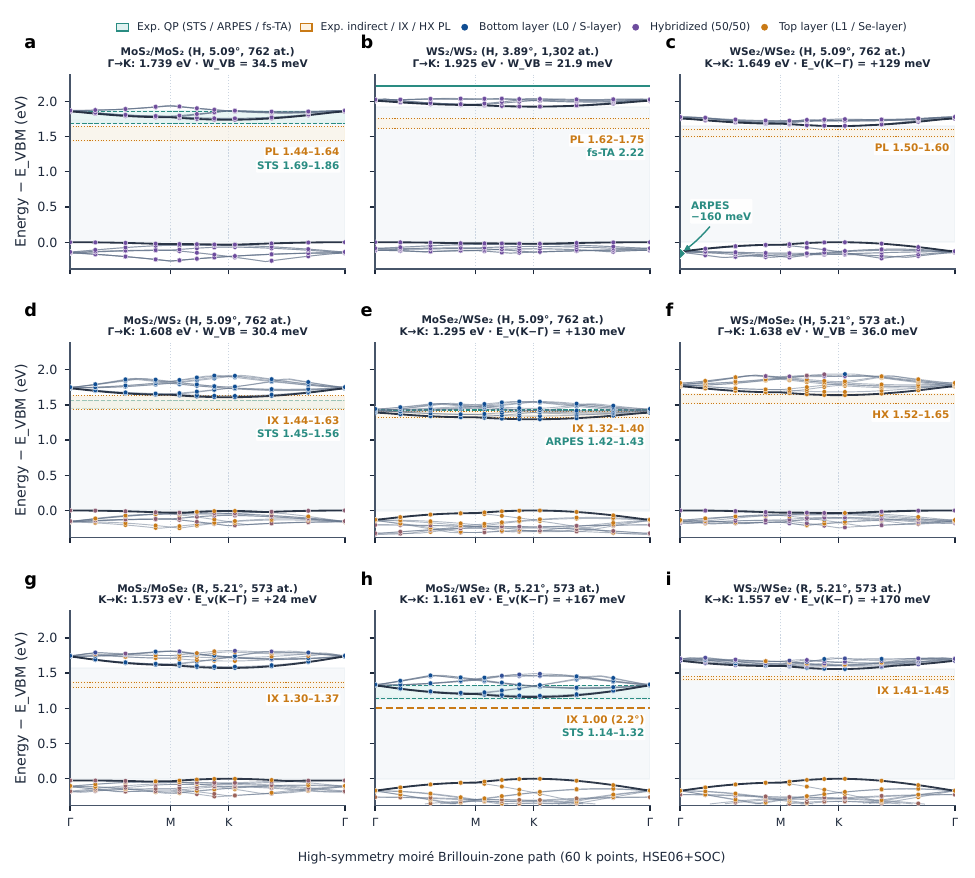}\par}
  \vspace{-1pt}
  \edfigcap{2}{Unified 60-$\mathbf{k}$-point HSE06+SOC moir\'e miniband gallery across all nine experimentally benchmarked interfaces.}
  {\scriptsize\setstretch{1.02}\noindent Layer-projected $\Gamma$--M--K--$\Gamma$ spinor miniband dispersions ($E - E_{\mathrm{VBM}}$; shared colour legend at top) for one unfolded ($L_i \not\equiv 0 \pmod 3$) representative relaxed moir\'e bilayer of each of the nine interfaces with verified experimental quasiparticle (teal) or indirect/interlayer/hybridized exciton PL (amber) benchmarks: \textbf{a}, H-MoS$_2$/MoS$_2$ ($5.09^\circ$, $762$ atoms)\cite{ResendizVazquez2026,Liu2014MoS2,vanderZande2014}; \textbf{b}, H-WS$_2$/WS$_2$ ($3.89^\circ$, $1{,}302$ atoms)\cite{Gao2026WS2,Yan2019}; \textbf{c}, H-WSe$_2$/WSe$_2$ ($5.09^\circ$, $762$ atoms; $\mu$-ARPES $E_v(K-\Gamma)=-160$\,meV marked at $\Gamma$)\cite{Pei2023,Scuri2020,Merkl2020}; \textbf{d}, H-MoS$_2$/WS$_2$ ($5.09^\circ$, $762$ atoms)\cite{Hill2016,Okada2018}; \textbf{e}, H-MoSe$_2$/WSe$_2$ ($5.09^\circ$, $762$ atoms)\cite{Graham2024,Nayak2017,Palekar2023}; \textbf{f}, H-WS$_2$/MoSe$_2$ ($5.21^\circ$, $573$ atoms)\cite{Alexeev2019,Zhang2020WS2MoSe2}; \textbf{g}, R-MoS$_2$/MoSe$_2$ ($5.21^\circ$, $573$ atoms)\cite{Zhang2018MoS2MoSe2,Naito2023,Alexeev2024}; \textbf{h}, R-MoS$_2$/WSe$_2$ ($5.21^\circ$, $573$ atoms)\cite{Zhang2017SciAdv,Pan2018,Chiu2015,Karni2022}; \textbf{i}, R-WS$_2$/WSe$_2$ ($5.21^\circ$, $573$ atoms)\cite{Jin2019,Yuan2020}. All nine structures pass Sylvester inertia and occupied-band index verification. Four unbenchmarked MoSe$_2$/MoSe$_2$ predictions lacking experimental fundamental or interlayer gap references are retained locally and omitted.\par}
\end{minipage}\par\clearpage
\begingroup\renewcommand{\arraystretch}{0.92}

\noindent\begin{minipage}{\textwidth}
\refstepcounter{edtable}\label{edtab:1}
\edtabcap{1}{Datasets, family-disjoint splits and independent blind-test performance.}
{\centering\scriptsize
\setlength{\tabcolsep}{4.2pt}
\resizebox{\textwidth}{!}{%
\begin{tabular}{@{}llrrrl@{}}
\toprule
Model / Dataset & Reference protocol & Train & Val & Test (families) & Blind-test MAE (unweighted, $\varepsilon_S = 5\times 10^{-3}$) \\
\midrule
\texttt{EquiformerV3-vdW} & VASP \texttt{vdW-DF-cx} & 15,700 & 2,060 & 2,015 (40) & $E = 0.1557$\,meV/atom;\; $\Delta E_{\mathrm{stack}} = 0.2037$\,meV/atom; \\
(\texttt{TMD-2L-FF}, 348 fam.) & $390$\,eV, 14 systems & & & 49,074 atoms & $F = 6.0931$\,meV/\AA\ ($F_{xy}=5.3870$, $F_z=7.5053$); \\
 & & & & 1,937 bilayers & $F_{\mathrm{COM}} = 0.8445$\,meV/\AA;\; $S = 0.0388$\,GPa \\
\addlinespace[1.5pt]
\texttt{S1-M-SK} baseline & ABACUS \textsc{hse06}+SOC & 1,186 & 227 & 269 (54) & $H = 0.2925$;\; $H_0 = 0.9341$;\; $\mathrm{IL} = 0.1880$;\; $\mathrm{SOC} = 0.0786$\,meV; \\
(pre-enrich., 300 ep) & \texttt{8 Bohr TZDP} & & & $6.63\times 10^{9}$ entries & Band $= 32.7448$\,meV (fail);\; Gap $= 122.0005$\,meV (fail) \\
\addlinespace[1.5pt]
\texttt{O(3)-Universal-XL} s137 & ABACUS \textsc{hse06}+SOC & 1,386 & 227 & 269 (54) & $H = 0.1583$;\; $H_0 = 0.5260$;\; $\mathrm{IL} = 0.1143$;\; $\mathrm{SOC} = 0.0358$\,meV; \\
(two-stage \textbf{S1+S2}) & \texttt{8 Bohr TZDP} & & & $6.63\times 10^{9}$ entries & Band $= 4.9684$\,meV;\; Gap $= 7.0945$\,meV \\
\addlinespace[1.5pt]
\texttt{O(3)-Universal-XL} s271 & Same as above & 1,386 & 227 & 269 (54) & $H = 0.1578$;\; $H_0 = 0.5229$;\; $\mathrm{IL} = 0.1144$;\; $\mathrm{SOC} = 0.0361$\,meV; \\
 & & & & & Band $= 4.7828$\,meV;\; Gap $= 7.9590$\,meV \\
\addlinespace[1.5pt]
\texttt{O(3)-Universal-XL} s409 & Same as above & 1,386 & 227 & 269 (54) & $H = 0.1620$;\; $H_0 = 0.5393$;\; $\mathrm{IL} = 0.1181$;\; $\mathrm{SOC} = 0.0362$\,meV; \\
 & & & & & Band $= 4.6253$\,meV;\; Gap $= 6.8710$\,meV \\
\addlinespace[1.5pt]
\textbf{3-seed committee} & Same as above & 1,386 & 227 & 269 (54) & $\mathbf{H = 0.1310}$;\; $\mathbf{H_0 = 0.4252}$;\; $\mathbf{\mathrm{IL} = 0.0957}$;\; $\mathbf{\mathrm{SOC} = 0.0330}$\,meV; \\
(equal-weight avg.) & & & & & \textbf{Band $= 4.5025$\,meV} ($7.27\times$);\; \textbf{Gap $= 6.7317$\,meV} ($18.12\times$) \\
\bottomrule
\end{tabular}}\par}
\end{minipage}\par\vspace{5pt}

\noindent\begin{minipage}{\textwidth}
\refstepcounter{edtable}\label{edtab:2}
\edtabcap{2}{Complete 13-group controlled architecture benchmark (epoch~120, seed 409, \texttt{TMD-2L-HSE-SOC}).}
{\centering\scriptsize
\setlength{\tabcolsep}{3.0pt}
\resizebox{\textwidth}{!}{%
\begin{tabular}{@{}clrlrrrrrrrrrr@{}}
\toprule
Grp & Architecture / config & Params & $H_0$ / $S_{ij}$ & $H$ & $H_0$ & IL & SOC & VBM$^\dagger$ & CBM$^\dagger$ & Gap$^\dagger$ & $K$-SOC$^\ddagger$ & Peak / Wall & Max step (s) \\
\midrule
\textbf{G} & \texttt{O(3)-Lebedev-XL96} $9$\,\AA & 50.17M & SK / yes & 0.1613 & 0.5374 & \textbf{0.1329} & 0.0359 & 7.92 & 8.71 & 8.97 & 3.24 & 45.6G / 9.19\,h & 0.393 \\
\textbf{I} & \texttt{O(3)-Lebedev-XL96} $8/9$\,\AA\ c8k & 53.16M & SK / yes & 0.1619 & 0.5415 & 0.1476 & 0.0353 & 7.43 & 9.22 & 11.28 & 2.99 & 35.9G / 9.25\,h & \textbf{0.361} \\
B & \texttt{O(3)-Universal-XL96} $9$\,\AA & 50.17M & SK / yes & 0.1620 & 0.5406 & 0.1331 & 0.0358 & 9.22 & 8.03 & 9.23 & 3.01 & 78.4G / 9.07\,h & 0.465 \\
H & \texttt{O(3)-Lebedev-XL96} $7.5/9$\,\AA\ c8k & 53.16M & SK / yes & 0.1684 & 0.5672 & 0.1582 & 0.0354 & 7.68 & 9.08 & 13.52 & 2.42 & 34.0G / 9.15\,h & 0.343 \\
C & \texttt{O(3)-Universal-XL64} $9$\,\AA & 40.60M & SK / yes & 0.2014 & 0.6471 & 0.1599 & 0.0529 & 12.90 & 9.13 & 14.44 & 3.16 & 62.3G / 9.02\,h & 0.376 \\
D & \texttt{O(3)-Lebedev-XL64} $9$\,\AA & 40.60M & SK / yes & 0.2016 & 0.6470 & 0.1611 & 0.0531 & 8.99 & 10.51 & 16.40 & \textbf{2.20} & 36.0G / 8.68\,h & 0.322 \\
F & \texttt{O(3)-Lebedev-XL96} $6/9$\,\AA\ c10k & 53.16M & SK / yes & 0.2091 & 0.7273 & 0.2164 & 0.0364 & 8.12 & 10.82 & 14.41 & 3.67 & 29.9G / 8.61\,h & 0.251 \\
E & \texttt{O(3)-Lebedev-XL64} $6/9$\,\AA\ c10k & 42.03M & SK / yes & 0.2710 & 0.9240 & 0.2710 & 0.0534 & 37.75 & 31.47 & 52.77 & 6.25 & \textbf{23.6G} / \textbf{8.27\,h} & 0.204 \\
\midrule
J & \texttt{DeepH-E3-repro-M} & 2.87M & none / no & 0.5871 & 2.0779 & 0.4815 & 0.0902 & 81.27 & 80.99 & 115.97 & 14.85 & 28.5G / 8.12\,h & 0.313 \\
K & \texttt{DeepH-E3-repro-XL96} c1 & 15.97M & none / no & 0.1675 & 0.5542 & 0.1579 & 0.0385 & 5.95 & 6.76 & 7.64 & 2.74 & 25.9G / 19.15\,h & 1.155 \\
L & \texttt{DeepH-2-repro-M} & 18.95M & none / no & 0.2583 & 0.8354 & 0.2156 & 0.0659 & 23.67 & 17.66 & 21.81 & 5.64 & 35.3G / 9.12\,h & 0.414 \\
M & \texttt{DeepH-2-repro-XL96} c1 & 88.81M & none / no & \textbf{0.1447} & \textbf{0.4404} & 0.1344 & 0.0462 & 7.01 & 8.38 & 12.78 & 2.73 & 23.8G / 25.06\,h & 1.401 \\
N & \texttt{SO(2)-Universal-XL96} c1 & 62.90M & SK / yes & 0.1936 & 0.6751 & 0.1786 & \textbf{0.0332} & \textbf{4.85} & \textbf{4.60} & \textbf{5.91} & 2.81 & 32.8G / 23.60\,h & 1.295 \\
\bottomrule
\end{tabular}}\par}
\vspace{3pt}
{\scriptsize\setstretch{1.02}\noindent All matrix metrics ($H, H_0, \mathrm{IL}, \mathrm{SOC}$, meV) cover $n = 227$ validation structures ($5.20\times 10^{9}$ Pauli entries). $^\dagger$Online band metrics (meV) cover the predefined $n = 20$ small-cell reference subset ($207/227$ structures unevaluated online); $^\ddagger$$n = 13$ isolated spin-polarized pairs. Peak reserved VRAM (GiB) and wall-clock time on H800 80\,GB; c8k/c10k/c1 denote activation-checkpointing edge thresholds. At best validation checkpoints ($\ne 120$): B ep116 (gap 8.86), H ep105 (15.50), I ep105 (12.21), J ep103 (115.99), K ep116 (6.88), L ep116 (21.61), M ep116 (12.30\,meV).\par}
\end{minipage}\par\vspace{5pt}

\noindent\begin{minipage}{\textwidth}
\refstepcounter{edtable}\label{edtab:3}
\edtabcap{3}{Committee uncertainty calibration (val $n=227$ $\to$ test $n=269$) and representative four-valley moir\'e anchors.}
{\centering\scriptsize
\setlength{\tabcolsep}{3.6pt}
\begin{tabular}{@{}lrrrrrrrr@{}}
\toprule
Channel & Val $n$ & $c_{95}$ & Val $\rho$ & Frozen gate (meV) & Test $n$ & Test $\rho$ & Raw $\to$ Cal.\ cov. & Pass / false rel. \\
\midrule
Total $H$ & 227 & 1.2155 & 0.9832 & $\le 0.8227$ & 269 & \textbf{0.9795} & $3.0\% \to 86.6\%$ & 269/269 / 0 \\
Interlayer & 201 & 1.2769 & 0.9785 & (ref.\ $p_{95}$: 0.5655) & 242 & \textbf{0.9670} & $15.3\% \to 93.0\%$ & --- \\
SOC & 227 & 2.2183 & 0.7738 & (ref.\ $p_{95}$: 0.0264) & 269 & \textbf{0.8426} & $0.0\% \to 93.3\%$ & --- \\
Fermi band & 227 & 4.6280 & 0.3662 & $\le 5.4019$ & 269 & 0.4630 & $14.1\% \to 94.8\%$ & 268/269 / 0 \\
Direct gap & 227 & 13.4517 & 0.2755 & $\le 3.7170$ & 269 & 0.2156 & $36.8\% \to 96.3\%$ & 169/269 / 0 \\
\bottomrule
\end{tabular}\par}
\vspace{3pt}
{\centering\scriptsize
\setlength{\tabcolsep}{3.4pt}
\resizebox{\textwidth}{!}{%
\begin{tabular}{@{}lrrrrrrr@{}}
\toprule
Moir\'e anchor (stacking, $\theta_{\mathrm{eff}}$) & Atoms & Mean $E_g$ (eV) & $W_{\mathrm{VB}}$ (meV) & $\sigma_{E_g}$ / 95\% (meV) & Fermi $\sigma$ / 95\% (meV) & $\sigma_{W_{\mathrm{VB}}}$ / 95\% (meV) & Rel.\ 95\% $\Delta W_{\mathrm{VB}}$ (status) \\
\midrule
\textbf{MoSe$_2$/MoSe$_2$ (H, $3.89^\circ$)} & 1,302 & 1.6296 & \textbf{6.36} & 1.259 / 16.93 & 1.365 / 6.32 & 0.503 / 2.33 & \textbf{36.6\%} (FB rev.) \\
MoSe$_2$/MoSe$_2$ (H, $5.09^\circ$) & 762 & 1.6526 & 13.58 & 1.225 / 16.47 & 1.221 / 5.65 & 0.764 / 3.54 & 26.0\% (FB rev.) \\
MoS$_2$/MoSe$_2$ (R, $3.00^\circ$) & 1,191 & 1.5939 & 7.50 & 3.524 / 47.40 & 3.066 / 14.19 & 0.438 / 2.03 & 27.0\% (FB rev.) \\
\textbf{MoS$_2$/MoSe$_2$ (R, $5.21^\circ$)} & 573 & 1.6457 & 10.61 & \textbf{4.314 / 58.03} & 2.651 / 12.27 & 0.819 / 3.79 & 35.7\% (Gap rev.) \\
\textbf{MoS$_2$/MoSe$_2$ (H, $5.21^\circ$)} & 573 & 1.6497 & 10.06 & \textbf{4.178 / 56.20} & 2.124 / 9.83 & 0.081 / 0.37 & 3.7\% (Gap rev.) \\
WSe$_2$/WSe$_2$ (R, $5.09^\circ$) & 762 & 1.6744 & 85.97 & 0.428 / 5.75 & 0.979 / 4.53 & 1.398 / 6.47 & 7.5\% (Pass) \\
\bottomrule
\end{tabular}}\par}
\vspace{3pt}
{\scriptsize\setstretch{1.02}\noindent All committee standard deviations use $\mathrm{ddof} = 1$ ($n = 3$ seeds). Across all $88$ relaxed moir\'e supercells $\le 4{,}902$ atoms ($5.21^\circ\text{--}1.16^\circ$, $573\text{--}4{,}902$ atoms) and $31$ four-valley anchors, automated multi-channel gating yields $79$ accepted, $7$ flat-band reviews (FB rev., $\Delta W_{\mathrm{VB},95}/W_{\mathrm{VB}}>20\%$) and $2$ conservative gap-gate flags (Gap rev., $>50$\,meV); full per-structure tables appear in Supplementary Tables~3 and 4.\par}
\end{minipage}\par\vspace{5pt}

\noindent\begin{minipage}{\textwidth}
\refstepcounter{edtable}\label{edtab:4}
\edtabcap{4}{Summary of 43 inertia-certified relaxed moir\'e bilayers across nine experimentally benchmarked TMD interfaces.}
{\centering\scriptsize
\setlength{\tabcolsep}{2.7pt}
\resizebox{\textwidth}{!}{%
\begin{tabular}{@{}lcrccclll@{}}
\toprule
Interface & $n$ & $\theta_{\mathrm{eff}}$ ($^\circ$) & $E_g$ (eV) & $E_{\mathrm{dir}}$ (eV) & Unfolded nature & Exp.\ QP (STS / ARPES / fs-TA) & Exp.\ indir.\ / IX PL & Lit.\ DFT / $GW$ (eV) \\
\midrule
MoS$_2$/MoS$_2$ & 4 & 3.89, 5.09 & 1.722--1.739 & 1.746--1.771 & Indir.\ $\Gamma \to K$ & 1.69--1.86\,(0.95$^\circ$)\cite{ResendizVazquez2026}; 2.1\,(4.9$^\circ$)\cite{Tilak2023} & 1.44--1.64\cite{Liu2014MoS2,vanderZande2014,Huang2014} & PBE 1.15--1.21; $G_0W_0$ 1.82--1.96\cite{He2014GW} \\
WS$_2$/WS$_2$ & 5 & 2.88--5.09 & 1.915--1.930 & 1.933--1.968 & Indir.\ $\Gamma \to K$ & 2.215\,(0$^\circ$ fs-TA)\cite{Gao2026WS2}; 1.03\,(HOPG)\cite{Molino2023} & 1.62--1.75\cite{Yan2019}; A 1.98--2.05\cite{Zheng2023} & PBE 1.30--1.40; $G_0W_0$ 1.98--2.05\cite{He2014GW} \\
WSe$_2$/WSe$_2$ & 2 & 5.09 & 1.644--1.649 & 1.644--1.649 & Direct $K \to K$ & VBM$=K$, $E_v$ 0.16\,eV\cite{Pei2023} & 1.50--1.60\cite{Scuri2020,Merkl2020} & $G_0W_0$ 1.66--1.71\cite{He2014GW} \\
\midrule
MoS$_2$/WS$_2$ & 4 & 3.89, 5.09 & 1.595--1.608 & 1.613--1.614 & Type-II $\Gamma \to K$ & 1.45--1.56\,(quartz STS)\cite{Hill2016} & 1.44--1.63\cite{Okada2018,Heo2015,Kiemle2020} & PBE 1.20; HSE 1.7\cite{Amin2015}; $GW$ 1.92--2.06\cite{Okada2018} \\
MoSe$_2$/WSe$_2$ & 4 & 3.89, 5.09 & 1.295--1.296 & 1.295--1.296 & Type-II $K \to K$ & 1.42--1.43\,(gated $\mu$-ARPES)\cite{Graham2024} & 1.32--1.40\cite{Nayak2017,Palekar2023} & PBE 0.95--1.0; HSE 1.5\cite{Amin2015}; $GW$ 1.51--1.86 \\
\midrule
MoS$_2$/MoSe$_2$ & 6 & 3.00--5.21 & 1.523--1.577 & 1.567--1.603 & Type-II $K \to K$$^\ast$ & --- & 1.30--1.37\cite{Zhang2018MoS2MoSe2,Naito2023,Alexeev2024} & HSE 1.34; PBE 0.96\cite{Kang2013APL} \\
MoS$_2$/WSe$_2$ & 6 & 3.00--5.21 & 1.114--1.167 & 1.159--1.213 & Type-II $K \to K$$^\ast$ & 1.14--1.30\cite{Zhang2017SciAdv}; 1.27\cite{Pan2018}; 1.32\cite{Chiu2015} & 1.00\,(2.2$^\circ$ IX)\cite{Karni2022} & PBE 0.54--0.72\cite{Pan2018}; HSE 0.91\cite{Kang2013APL} \\
WS$_2$/WSe$_2$ & 6 & 3.00--5.21 & 1.510--1.565 & 1.557--1.610 & Type-II $K \to K$$^\ast$ & $\Gamma$-gap 450\,meV\cite{Stansbury2021}; flat 10\,meV\cite{Li2021NatMater} & 1.41--1.45\cite{Jin2019,Yuan2020} & PBE 0.87--1.14\cite{Yuan2020}; HSE 1.32\cite{Kang2013APL} \\
WS$_2$/MoSe$_2$ & 6 & 3.00--5.21 & 1.606--1.666 & 1.606--1.671 & Hybr.\ $\Gamma \to K$$^\ast$ & Type-I/II tr-ARPES\cite{Guo2025NatCommun} & 1.52--1.65\cite{Alexeev2019,Zhang2020WS2MoSe2} & PBE 1.31; HSE 1.72\cite{Kang2013APL}; $GW$ 1.86--1.92\cite{Guo2025NatCommun} \\
\bottomrule
\end{tabular}}\par}
\vspace{3pt}
{\scriptsize\setstretch{1.02}\noindent $^\ast$Momentum-indirect in real space due to lattice mismatch; $903$- and $1{,}191$-atom supercells ($L_1 = 144, 189 \equiv 0 \pmod 3$) fold the monolayer $K$ valley to supercell $\Gamma$, resolved via invariant layer weights (Supplementary Note~4). All $43$ displayed structures pass Sylvester inertia and occupied-band index verification. Four additional MoSe$_2$/MoSe$_2$ predictions lacking experimental fundamental or interlayer gap references are retained locally and omitted.\par}
\end{minipage}\par\endgroup

\end{document}


{\centering\large\itshape Supplementary Information\par}
\paperHeader

\section*{Supplementary Note 1: Complete wave summary of the 35-run MoS$_2$ force-field ablation}
All 35 controlled experiments on \texttt{MoS2-FF-Ablation} ($1{,}765$ train, $245$ validation, $226$ blind test; VASP \texttt{vdW-DF-cx}, $390$\,eV cutoff, strict FP32) ran 500 epochs with cosine decay (seed~2026). Five experimental waves systematically isolated \textbf{EquiformerV3 Trunk} capacity (XS/S/M/L/XL, $0.11\text{--}5.48\text{M}$ parameters), short-range cutoff ($r_{\max} = 5.0/6.0/7.0$\,\AA), nuclear repulsion bridging (\textbf{ZBL Repulsion Bridge}, 4 switch windows), dispersion parameterization (tabular, fitted, learnable, $l=2$ anisotropic, multipole and \textbf{Periodic C6 Dispersion Head} refits at $12/15/20$\,\AA), periodic Ewald electrostatics (linear, embedded, charge-attention, 4-channel Coulomb-kernel), and multi-module combinations.

Crucially, chasing excessive $20$\,\AA\ errors in the legacy unrefitted $C_6$ table revealed a factor of $2.1\times$ coefficient inflation caused by minimum-image truncation ($4.77$\,\AA\ half-width on a $3\times 3$ supercell) omitting $53\%$ of outer periodic images. Refitting under the exact full-periodic neighbour kernel on $52$ bilayer tail records ($d = 10\text{--}15$\,\AA) reduced $20$\,\AA\ far-field tail MAE by $82\%$ ($1.207 \to 0.217$\,meV\,atom$^{-1}$) and yielded the absolute well-depth error of $0.027$\,meV\,atom$^{-1}$. Switching the refitted model to $12$\,\AA\ ($[4.5, 6.0, 10.0, 12.0]$\,\AA) lowered far-field tail error further to $0.092$\,meV\,atom$^{-1}$ ($-94\%$ vs baseline) and eliminated anisotropic-ripple blind-test drift ($0.467$ vs $0.674$ at $15$\,\AA\ and $0.722$\,meV\,atom$^{-1}$ at $20$\,\AA). Vectorizing periodic Ewald with axis-specific ellipsoidal $k$-grid bounds accelerated two-dimensional vacuum-cell training roughly $20\times$ ($\sim 240 \to 12$\,s per epoch), and aligns identically with PME/P3M inference backends ($O(N\log N)$) without retraining.

\begin{table}[ht!]
\centering
\caption{\textbf{Representative configurations from the 35-run \texttt{MoS2-FF-Ablation} study.} Units: energy and PES in meV\,atom$^{-1}$, force in meV\,\AA$^{-1}$, stress in GPa, collision barrier in eV. Composite score $= E + F + 1.5\,\mathrm{PES} + 1.5\,\mathrm{Tail} + 20\,S$ (validation only).}
\scriptsize
\setlength{\tabcolsep}{3.5pt}
\resizebox{\textwidth}{!}{%
\begin{tabular}{@{}llrrrrrrrr@{}}
\toprule
Run & Configuration ($r_{\max}=6.0$\,\AA\ unless noted) & Score & Val $E/F/F_z$ & PES / Tail & Well err. & Test $E/F/S$ & 0.60\,\AA\ (eV) & Gate \\
\midrule
B00 & Baseline M (1.42M), no physics heads & 12.31 & 0.465 / 7.65 / 9.88 & 0.58 / 1.551 & 0.02 & 0.336 / 22.72 / 0.0514 & $+2.5$ & Fail \\
E05 & Short cutoff $r_{\max} = 5.0$\,\AA & 17.09 & 0.624 / 11.66 / 17.56 & 1.16 / 1.551 & 0.91 & 0.617 / 25.12 / 0.0337 & $+2.8$ & Fail \\
E06 & Wide cutoff $r_{\max} = 7.0$\,\AA & 13.42 & 0.392 / 9.22 / 12.24 & 0.48 / 1.478 & 0.46 & 0.435 / 28.13 / 0.0463 & $+3.0$ & Fail \\
E07 & M + ZBL Repulsion Bridge $[0.26, 0.80]$ & 12.42 & 0.409 / 7.89 / 10.65 & 0.53 / 1.551 & 0.38 & 0.362 / 23.32 / 0.0525 & $+703.7$ & Pass \\
E12 & M + unrefit C6 disp.\ ($20$\,\AA) & 12.77 & 0.484 / 8.15 / 10.97 & 0.85 / 1.207 & 0.02 & 0.442 / 22.54 / 0.0526 & $+3.5$ & Fail \\
E14 & M + $l=2$ anisotropic disp.\ ($20$\,\AA) & 12.48 & 0.428 / 8.93 / 12.63 & 0.64 / 0.730 & 0.04 & 0.361 / 22.97 / 0.0492 & $+2.9$ & Fail \\
E15 & M + multipole disp.\ ($20$\,\AA) & 12.25 & 0.444 / 8.70 / 11.52 & 0.62 / 0.702 & 0.04 & 0.366 / 23.93 / 0.0539 & $+3.5$ & Fail \\
E23 & M + 4-ch Ewald kernel & 12.12 & 0.412 / 7.66 / 9.73 & 0.54 / 1.551 & 0.08 & 0.313 / 22.65 / 0.0495 & $+2.8$ & Fail \\
E28 & M + ZBL + multipole ($12$\,\AA) + Ewald & 11.09 & 0.423 / 8.75 / 12.08 & 0.41 / 0.191 & 0.55 & 0.321 / 24.05 / 0.0477 & $+703.7$ & Pass \\
E34 & M + ZBL + Periodic C6 ($20$\,\AA) & 11.35 & 0.408 / 8.80 / 11.90 & 0.56 / 0.217 & \textbf{0.03} & 0.464 / 24.12 / 0.0488 & $+703.5$ & Pass \\
E33 & M + ZBL + Periodic C6 ($15$\,\AA) & 12.00 & 0.457 / 9.44 / 13.53 & 0.52 / 0.166 & 0.40 & 0.447 / 24.89 / 0.0471 & $+703.6$ & Pass \\
\textbf{E32} & \textbf{M + ZBL + Periodic C6 ($12$\,\AA)} & \textbf{10.33} & \textbf{0.398 / 8.13 / 10.51} & \textbf{0.43 / 0.092} & 0.43 & 0.358 / 23.01 / 0.0488 & $\mathbf{+703.6}$ & \textbf{Pass} \\
\bottomrule
\end{tabular}}
\end{table}

\section*{Supplementary Note 2: Targeted non-equilibrium enrichment and hybrid-exchange tail handling}
To cover high-uncertainty non-equilibrium regimes identified during early \textsc{hse06}+SOC training, $200$ single-point ABACUS \textsc{hse06}+SOC (\texttt{8 Bohr TZDP}) configurations from $37$ independent structural families were appended strictly to the training split of \texttt{TMD-2L-HSE-SOC} ($1{,}186 \to 1{,}386$), leaving the $227$ validation and $269$ test structures untouched (Supplementary Table~2). Additionally, ABACUS localized resolution of the identity (LRI) exact-exchange evaluation introduces weak one-sided Hamiltonian tail blocks outside the non-zero overlap support (magnitudes as low as $9.68\times 10^{-5}$\,eV); a bounded Hermitian symmetrization tolerance of $10^{-3}$\,eV preserves matrix Hermiticity without distorting physical couplings.

\begin{table}[ht!]
\centering
\caption{\textbf{Composition of the 200 targeted non-equilibrium training structures added to \texttt{TMD-2L-HSE-SOC}.}}
\scriptsize
\resizebox{\textwidth}{!}{%
\begin{tabular}{@{}lrrl@{}}
\toprule
Non-equilibrium regime & Count & Share & Coverage and physical purpose \\
\midrule
Interlayer compression & 60 & 30.0\% & All 10 bilayer interfaces; constrains short-distance $p_z/d_{z^2}$ hopping and diffuse overlap \\
Ripple and shear & 87 & 43.5\% & 29 monolayers + 58 bilayers (all 10 interfaces); breaks mirror/$C_3$ symmetry for domain walls \\
Thermal distortion (400--650\,K) & 53 & 26.5\% & 7 monolayers + 46 bilayers (all 10 interfaces); improves finite-temperature phonon transfer \\
\midrule
Total enrichment (37 new families) & 200 & 100.0\% & Monolayers: 36; Bilayers: 164 (validation $n=227$ and test $n=269$ strictly frozen) \\
\bottomrule
\end{tabular}}
\end{table}

\section*{Supplementary Note 3: Streaming GPU Bloch solver benchmarks and full 88-supercell UQ audit}
Naive batched generalized diagonalization of $114$-atom moir\'e test cells (matrix dimension $9{,}576$) allocated $(n_k, D, D)$ complex double-precision buffers exceeding $85$\,GB GPU memory, triggering CPU fallback stalls $> 3$\,h. Switching to streaming single-$k$-point windowed GPU evaluation stabilized blind-test memory at $13.4\text{--}15.3$\,GB with zero out-of-memory failures and numerical agreement better than $2.3\times 10^{-11}$\,meV:
\begin{itemize}
  \item dimension $1{,}008$ streaming windowed CUDA: $7.211 \to 3.148$\,s ($2.29\times$ speedup, max diff $1.71\times 10^{-12}$\,meV);
  \item dimension $1{,}008$ six-member committee CUDA ($O(1)$ memory): $18.793 \to 10.285$\,s ($1.83\times$, max diff $3.07\times 10^{-12}$\,meV);
  \item dimension $512$, $n_k = 15$ spinful path solve: CPU $2.815$\,s $\to$ CUDA $0.678$\,s ($4.15\times$, max diff $1.38\times 10^{-14}$\,eV).
\end{itemize}

All $88$ relaxed moir\'e supercells $\le 4{,}902$ atoms ($5.21^\circ \to 1.16^\circ$; $44$ R-stacked, $44$ H-stacked) cleared every validation-frozen real-space gate ($\sigma_H$ mean $0.0399\text{--}0.0826$\,meV, overall mean $0.0611$\,meV; $p_{95}$ $0.0498\text{--}0.1090$\,meV $\le 0.2019$\,meV; worst local domain $p_{95} \le 0.1118$\,meV $\le 0.25$\,meV; Supplementary Table~3). Element-wise maxima $\sigma_{H,\max}$ ($17.14\text{--}57.75$\,meV) are driven by onsite $H_0$ in $65$ structures and interlayer $H_0$ in $23$ Se-containing structures. Twelve larger $0.987^\circ$, $20{,}202$-atom homobilayers exceed single-GPU 80\,GB sharding limits and are excluded. All $31$ four-valley ($\Gamma, M, K, Q$) degenerate first-order perturbative band-UQ anchors—covering all $11$ candidates with single-seed $W_{\mathrm{VB}} < 20$\,meV—are listed in Supplementary Table~4.

{\scriptsize\setlength{\tabcolsep}{2.4pt}
\begin{longtable}{@{}rlrrrrrrlc@{}}
\caption{\textbf{Structure-by-structure committee real-space $\sigma_H$ audit across all 88 relaxed moir\'e supercells $\le 4{,}902$ atoms ($\mathrm{ddof} = 1$, units in meV).} Asterisks denote the 31 anchors that additionally received four-valley perturbative band UQ (Supplementary Table~4). Channel abbreviations: on, onsite; IL, interlayer. Status: Acc., accepted ($79$); FB, flat-band review ($7$); Gap, conservative gap-gate review ($2$).}\label{stab:3}\\
\toprule
ID & Interface (stack, $\theta_{\mathrm{eff}}$) & Atoms & Mean $\sigma_H$ & $p_{95}$ $\sigma_H$ & Max (ch.) & IL mean/$p_{95}$ & SOC & Dom.\ $p_{95}$ & Status \\
\midrule
\endfirsthead
\toprule
ID & Interface (stack, $\theta_{\mathrm{eff}}$) & Atoms & Mean $\sigma_H$ & $p_{95}$ $\sigma_H$ & Max (ch.) & IL mean/$p_{95}$ & SOC & Dom.\ $p_{95}$ & Status \\
\midrule
\endhead
32470$^\ast$ & MoS$_2$/MoSe$_2$ (R, $5.21^\circ$) & 573 & 0.0629 & 0.0852 & 45.31 (on) & 0.1855/0.2606 & 0.0099 & XM: 0.0935 & Gap \\
32591$^\ast$ & MoS$_2$/WSe$_2$ (R, $5.21^\circ$) & 573 & 0.0649 & 0.0878 & 29.65 (on) & 0.1866/0.2637 & 0.0111 & XM: 0.0960 & Acc. \\
32960 & WS$_2$/MoSe$_2$ (R, $5.21^\circ$) & 573 & 0.0627 & 0.0843 & 44.48 (on) & 0.1793/0.2468 & 0.0105 & XM: 0.0917 & Acc. \\
33081 & WS$_2$/WSe$_2$ (R, $5.21^\circ$) & 573 & 0.0616 & 0.0839 & 30.41 (on) & 0.1729/0.2446 & 0.0115 & XM: 0.0922 & Acc. \\
32570$^\ast$ & MoS$_2$/MoSe$_2$ (H, $5.21^\circ$) & 573 & 0.0661 & 0.0917 & 48.59 (on) & 0.2172/0.3108 & 0.0100 & AA': 0.1006 & Gap \\
32691$^\ast$ & MoS$_2$/WSe$_2$ (H, $5.21^\circ$) & 573 & 0.0678 & 0.0931 & 30.30 (IL) & 0.2184/0.3128 & 0.0112 & AA': 0.1026 & Acc. \\
33060 & WS$_2$/MoSe$_2$ (H, $5.21^\circ$) & 573 & 0.0661 & 0.0897 & 47.74 (on) & 0.2093/0.2898 & 0.0106 & AA': 0.0989 & Acc. \\
33181 & WS$_2$/WSe$_2$ (H, $5.21^\circ$) & 573 & 0.0645 & 0.0884 & 32.55 (on) & 0.2038/0.2909 & 0.0116 & AA': 0.0996 & Acc. \\
32148 & MoS$_2$/MoS$_2$ (H, $5.09^\circ$) & 762 & 0.0438 & 0.0524 & 18.56 (on) & 0.1324/0.1907 & 0.0067 & AA': 0.0562 & Acc. \\
32396$^\ast$ & MoS$_2$/WS$_2$ (H, $5.09^\circ$) & 762 & 0.0439 & 0.0523 & 22.15 (on) & 0.1379/0.1847 & 0.0073 & AA': 0.0571 & Acc. \\
32886$^\ast$ & WS$_2$/WS$_2$ (H, $5.09^\circ$) & 762 & 0.0440 & 0.0533 & 19.63 (on) & 0.1341/0.1853 & 0.0080 & AA': 0.0580 & Acc. \\
33376$^\ast$ & MoSe$_2$/MoSe$_2$ (H, $5.09^\circ$) & 762 & 0.0826 & 0.1079 & 41.30 (IL) & 0.3020/0.4481 & 0.0123 & SP: 0.1102 & FB \\
33624$^\ast$ & MoSe$_2$/WSe$_2$ (H, $5.09^\circ$) & 762 & 0.0813 & 0.1072 & 48.34 (IL) & 0.2945/0.4401 & 0.0132 & SP: 0.1115 & Acc. \\
33872$^\ast$ & WSe$_2$/WSe$_2$ (H, $5.09^\circ$) & 762 & 0.0814 & 0.1090 & 34.75 (on) & 0.2897/0.4401 & 0.0141 & SP: 0.1109 & Acc. \\
32027 & MoS$_2$/MoS$_2$ (R, $5.09^\circ$) & 762 & 0.0460 & 0.0536 & 19.96 (on) & 0.1339/0.1836 & 0.0068 & XM: 0.0555 & Acc. \\
32275$^\ast$ & MoS$_2$/WS$_2$ (R, $5.09^\circ$) & 762 & 0.0433 & 0.0515 & 25.71 (on) & 0.1301/0.1781 & 0.0073 & XM: 0.0532 & Acc. \\
32765$^\ast$ & WS$_2$/WS$_2$ (R, $5.09^\circ$) & 762 & 0.0434 & 0.0523 & 19.96 (on) & 0.1245/0.1765 & 0.0079 & XM: 0.0545 & Acc. \\
33255$^\ast$ & MoSe$_2$/MoSe$_2$ (R, $5.09^\circ$) & 762 & 0.0779 & 0.0992 & 38.95 (IL) & 0.2660/0.3983 & 0.0121 & XM: 0.1042 & Acc. \\
33503$^\ast$ & MoSe$_2$/WSe$_2$ (R, $5.09^\circ$) & 762 & 0.0783 & 0.1005 & 35.47 (on) & 0.2632/0.3962 & 0.0130 & XM: 0.1056 & Acc. \\
33751$^\ast$ & WSe$_2$/WSe$_2$ (R, $5.09^\circ$) & 762 & 0.0776 & 0.1000 & 40.44 (on) & 0.2563/0.3971 & 0.0140 & XM: 0.1033 & Acc. \\
32468$^\ast$ & MoS$_2$/MoSe$_2$ (R, $3.96^\circ$) & 903 & 0.0629 & 0.0850 & 39.94 (on) & 0.1897/0.2693 & 0.0099 & XM: 0.0964 & FB \\
32589$^\ast$ & MoS$_2$/WSe$_2$ (R, $3.96^\circ$) & 903 & 0.0631 & 0.0861 & 28.25 (IL) & 0.1878/0.2681 & 0.0110 & XM: 0.0961 & Acc. \\
32958$^\ast$ & WS$_2$/MoSe$_2$ (R, $3.96^\circ$) & 903 & 0.0618 & 0.0835 & 54.16 (on) & 0.1825/0.2537 & 0.0104 & XM: 0.0935 & Acc. \\
33079$^\ast$ & WS$_2$/WSe$_2$ (R, $3.96^\circ$) & 903 & 0.0603 & 0.0828 & 32.90 (on) & 0.1732/0.2490 & 0.0115 & XM: 0.0915 & Acc. \\
32572$^\ast$ & MoS$_2$/MoSe$_2$ (H, $3.96^\circ$) & 903 & 0.0649 & 0.0904 & 46.27 (on) & 0.2177/0.3101 & 0.0099 & AA': 0.1014 & FB \\
32693$^\ast$ & MoS$_2$/WSe$_2$ (H, $3.96^\circ$) & 903 & 0.0652 & 0.0908 & 32.83 (IL) & 0.2175/0.3080 & 0.0110 & AA': 0.1017 & Acc. \\
33062$^\ast$ & WS$_2$/MoSe$_2$ (H, $3.96^\circ$) & 903 & 0.0643 & 0.0882 & 52.05 (on) & 0.2098/0.2912 & 0.0105 & AA': 0.0996 & Acc. \\
33183$^\ast$ & WS$_2$/WSe$_2$ (H, $3.96^\circ$) & 903 & 0.0638 & 0.0883 & 32.34 (on) & 0.2050/0.2924 & 0.0116 & AA': 0.1000 & Acc. \\
32574 & MoS$_2$/MoSe$_2$ (H, $3.00^\circ$) & 1,191 & 0.0665 & 0.0927 & 54.52 (on) & 0.2227/0.3222 & 0.0100 & AA': 0.1069 & Acc. \\
32695 & MoS$_2$/WSe$_2$ (H, $3.00^\circ$) & 1,191 & 0.0666 & 0.0932 & 35.41 (IL) & 0.2218/0.3211 & 0.0111 & AA': 0.1066 & Acc. \\
33064$^\ast$ & WS$_2$/MoSe$_2$ (H, $3.00^\circ$) & 1,191 & 0.0629 & 0.0882 & 47.86 (on) & 0.2083/0.2886 & 0.0105 & AA': 0.0980 & Acc. \\
33185 & WS$_2$/WSe$_2$ (H, $3.00^\circ$) & 1,191 & 0.0639 & 0.0897 & 36.42 (on) & 0.2064/0.2976 & 0.0116 & AA': 0.1015 & Acc. \\
32466$^\ast$ & MoS$_2$/MoSe$_2$ (R, $3.00^\circ$) & 1,191 & 0.0646 & 0.0886 & 57.75 (on) & 0.1977/0.2858 & 0.0100 & XM: 0.1035 & FB \\
32587 & MoS$_2$/WSe$_2$ (R, $3.00^\circ$) & 1,191 & 0.0646 & 0.0889 & 33.89 (on) & 0.1953/0.2824 & 0.0111 & XM: 0.1027 & Acc. \\
32956$^\ast$ & WS$_2$/MoSe$_2$ (R, $3.00^\circ$) & 1,191 & 0.0599 & 0.0824 & 46.60 (on) & 0.1788/0.2463 & 0.0104 & XM: 0.0915 & Acc. \\
33077 & WS$_2$/WSe$_2$ (R, $3.00^\circ$) & 1,191 & 0.0616 & 0.0850 & 41.17 (on) & 0.1789/0.2583 & 0.0115 & XM: 0.0959 & Acc. \\
32023$^\ast$ & MoS$_2$/MoS$_2$ (R, $3.89^\circ$) & 1,302 & 0.0423 & 0.0507 & 19.61 (on) & 0.1303/0.1794 & 0.0066 & XM: 0.0516 & Acc. \\
32271$^\ast$ & MoS$_2$/WS$_2$ (R, $3.89^\circ$) & 1,302 & 0.0430 & 0.0515 & 25.06 (on) & 0.1309/0.1784 & 0.0073 & MX: 0.0541 & Acc. \\
32761 & WS$_2$/WS$_2$ (R, $3.89^\circ$) & 1,302 & 0.0417 & 0.0512 & 18.86 (on) & 0.1234/0.1744 & 0.0079 & XM: 0.0541 & Acc. \\
33251$^\ast$ & MoSe$_2$/MoSe$_2$ (R, $3.89^\circ$) & 1,302 & 0.0758 & 0.0991 & 29.69 (IL) & 0.2641/0.3989 & 0.0120 & XM: 0.1030 & Acc. \\
33499 & MoSe$_2$/WSe$_2$ (R, $3.89^\circ$) & 1,302 & 0.0765 & 0.0998 & 44.76 (IL) & 0.2628/0.4022 & 0.0130 & XM: 0.1051 & Acc. \\
33747 & WSe$_2$/WSe$_2$ (R, $3.89^\circ$) & 1,302 & 0.0754 & 0.0995 & 39.39 (on) & 0.2536/0.3923 & 0.0139 & XM: 0.1021 & Acc. \\
32152$^\ast$ & MoS$_2$/MoS$_2$ (H, $3.89^\circ$) & 1,302 & 0.0427 & 0.0518 & 17.88 (on) & 0.1313/0.1881 & 0.0066 & AA': 0.0561 & FB \\
32400$^\ast$ & MoS$_2$/WS$_2$ (H, $3.89^\circ$) & 1,302 & 0.0436 & 0.0528 & 21.64 (on) & 0.1380/0.1880 & 0.0073 & AA': 0.0581 & FB \\
32890 & WS$_2$/WS$_2$ (H, $3.89^\circ$) & 1,302 & 0.0425 & 0.0522 & 19.79 (on) & 0.1332/0.1856 & 0.0079 & AA': 0.0576 & Acc. \\
33380$^\ast$ & MoSe$_2$/MoSe$_2$ (H, $3.89^\circ$) & 1,302 & 0.0791 & 0.1052 & 52.88 (IL) & 0.2975/0.4485 & 0.0122 & AA': 0.1085 & FB \\
33628 & MoSe$_2$/WSe$_2$ (H, $3.89^\circ$) & 1,302 & 0.0796 & 0.1067 & 33.05 (on) & 0.2934/0.4633 & 0.0131 & A'B: 0.1118 & Acc. \\
33876 & WSe$_2$/WSe$_2$ (H, $3.89^\circ$) & 1,302 & 0.0786 & 0.1072 & 36.13 (IL) & 0.2848/0.4533 & 0.0140 & AA': 0.1094 & Acc. \\
32576 & MoS$_2$/MoSe$_2$ (H, $2.05^\circ$) & 1,743 & 0.0642 & 0.0909 & 46.19 (on) & 0.2190/0.3155 & 0.0099 & AA': 0.1037 & Acc. \\
32697 & MoS$_2$/WSe$_2$ (H, $2.05^\circ$) & 1,743 & 0.0644 & 0.0915 & 36.45 (IL) & 0.2183/0.3133 & 0.0110 & AA': 0.1037 & Acc. \\
33066 & WS$_2$/MoSe$_2$ (H, $2.05^\circ$) & 1,743 & 0.0622 & 0.0873 & 51.54 (on) & 0.2078/0.2900 & 0.0104 & AA': 0.0981 & Acc. \\
33187 & WS$_2$/WSe$_2$ (H, $2.05^\circ$) & 1,743 & 0.0633 & 0.0896 & 54.84 (on) & 0.2081/0.3032 & 0.0115 & AA': 0.1034 & Acc. \\
32464 & MoS$_2$/MoSe$_2$ (R, $2.05^\circ$) & 1,743 & 0.0612 & 0.0848 & 46.13 (on) & 0.1900/0.2734 & 0.0098 & XM: 0.0978 & Acc. \\
32585 & MoS$_2$/WSe$_2$ (R, $2.05^\circ$) & 1,743 & 0.0619 & 0.0860 & 30.57 (IL) & 0.1895/0.2747 & 0.0109 & XM: 0.0984 & Acc. \\
32954 & WS$_2$/MoSe$_2$ (R, $2.05^\circ$) & 1,743 & 0.0591 & 0.0817 & 49.98 (on) & 0.1788/0.2488 & 0.0103 & XM: 0.0920 & Acc. \\
33075 & WS$_2$/WSe$_2$ (R, $2.05^\circ$) & 1,743 & 0.0611 & 0.0851 & 54.75 (on) & 0.1823/0.2706 & 0.0115 & XM: 0.0998 & Acc. \\
32462 & MoS$_2$/MoSe$_2$ (R, $1.16^\circ$) & 2,310 & 0.0598 & 0.0834 & 41.06 (on) & 0.1865/0.2657 & 0.0097 & XM: 0.0951 & Acc. \\
32583 & MoS$_2$/WSe$_2$ (R, $1.16^\circ$) & 2,310 & 0.0596 & 0.0836 & 29.28 (IL) & 0.1824/0.2590 & 0.0108 & XM: 0.0936 & Acc. \\
32952 & WS$_2$/MoSe$_2$ (R, $1.16^\circ$) & 2,310 & 0.0583 & 0.0812 & 48.24 (on) & 0.1777/0.2466 & 0.0103 & XM: 0.0914 & Acc. \\
33073 & WS$_2$/WSe$_2$ (R, $1.16^\circ$) & 2,310 & 0.0578 & 0.0814 & 32.37 (on) & 0.1709/0.2449 & 0.0113 & XM: 0.0909 & Acc. \\
32578 & MoS$_2$/MoSe$_2$ (H, $1.16^\circ$) & 2,310 & 0.0627 & 0.0894 & 46.35 (on) & 0.2164/0.3099 & 0.0098 & AA': 0.1005 & Acc. \\
32699 & MoS$_2$/WSe$_2$ (H, $1.16^\circ$) & 2,310 & 0.0632 & 0.0902 & 38.31 (IL) & 0.2160/0.3083 & 0.0109 & AA': 0.1006 & Acc. \\
33068 & WS$_2$/MoSe$_2$ (H, $1.16^\circ$) & 2,310 & 0.0615 & 0.0869 & 49.93 (on) & 0.2072/0.2881 & 0.0104 & AA': 0.0974 & Acc. \\
33189 & WS$_2$/WSe$_2$ (H, $1.16^\circ$) & 2,310 & 0.0612 & 0.0874 & 35.44 (on) & 0.2027/0.2894 & 0.0114 & AA': 0.0980 & Acc. \\
32155 & MoS$_2$/MoS$_2$ (H, $2.88^\circ$) & 2,382 & 0.0417 & 0.0510 & 17.27 (on) & 0.1306/0.1869 & 0.0066 & AA': 0.0555 & Acc. \\
32403 & MoS$_2$/WS$_2$ (H, $2.88^\circ$) & 2,382 & 0.0421 & 0.0514 & 20.95 (on) & 0.1370/0.1849 & 0.0072 & AA': 0.0570 & Acc. \\
32893 & WS$_2$/WS$_2$ (H, $2.88^\circ$) & 2,382 & 0.0415 & 0.0517 & 19.52 (on) & 0.1329/0.1858 & 0.0078 & AA': 0.0571 & Acc. \\
33383 & MoSe$_2$/MoSe$_2$ (H, $2.88^\circ$) & 2,382 & 0.0778 & 0.1051 & 45.65 (IL) & 0.2959/0.4406 & 0.0121 & AA': 0.1087 & Acc. \\
33631 & MoSe$_2$/WSe$_2$ (H, $2.88^\circ$) & 2,382 & 0.0774 & 0.1052 & 44.62 (IL) & 0.2892/0.4399 & 0.0131 & A'B: 0.1095 & Acc. \\
33879 & WSe$_2$/WSe$_2$ (H, $2.88^\circ$) & 2,382 & 0.0768 & 0.1054 & 46.44 (IL) & 0.2815/0.4313 & 0.0140 & AA': 0.1089 & Acc. \\
32020 & MoS$_2$/MoS$_2$ (R, $2.88^\circ$) & 2,382 & 0.0416 & 0.0501 & 19.02 (on) & 0.1300/0.1788 & 0.0066 & XM: 0.0518 & Acc. \\
32268 & MoS$_2$/WS$_2$ (R, $2.88^\circ$) & 2,382 & 0.0414 & 0.0501 & 24.81 (on) & 0.1291/0.1765 & 0.0072 & MX: 0.0532 & Acc. \\
32758 & WS$_2$/WS$_2$ (R, $2.88^\circ$) & 2,382 & 0.0407 & 0.0504 & 18.08 (on) & 0.1228/0.1748 & 0.0078 & XM: 0.0543 & Acc. \\
33248 & MoSe$_2$/MoSe$_2$ (R, $2.88^\circ$) & 2,382 & 0.0737 & 0.0976 & 32.02 (IL) & 0.2605/0.3881 & 0.0120 & MX: 0.1025 & Acc. \\
33496 & MoSe$_2$/WSe$_2$ (R, $2.88^\circ$) & 2,382 & 0.0740 & 0.0983 & 33.90 (on) & 0.2575/0.3846 & 0.0129 & XM: 0.1041 & Acc. \\
33744 & WSe$_2$/WSe$_2$ (R, $2.88^\circ$) & 2,382 & 0.0732 & 0.0974 & 37.63 (on) & 0.2491/0.3792 & 0.0138 & XM: 0.1011 & Acc. \\
32015 & MoS$_2$/MoS$_2$ (R, $2.00^\circ$) & 4,902 & 0.0411 & 0.0498 & 18.63 (on) & 0.1295/0.1786 & 0.0066 & XM: 0.0516 & Acc. \\
32263 & MoS$_2$/WS$_2$ (R, $2.00^\circ$) & 4,902 & 0.0409 & 0.0499 & 24.58 (on) & 0.1287/0.1762 & 0.0072 & MX: 0.0533 & Acc. \\
32753 & WS$_2$/WS$_2$ (R, $2.00^\circ$) & 4,902 & 0.0399 & 0.0499 & 17.89 (on) & 0.1219/0.1734 & 0.0078 & XM: 0.0539 & Acc. \\
33243 & MoSe$_2$/MoSe$_2$ (R, $2.00^\circ$) & 4,902 & 0.0726 & 0.0973 & 33.94 (IL) & 0.2589/0.3864 & 0.0119 & XM: 0.1018 & Acc. \\
33491 & MoSe$_2$/WSe$_2$ (R, $2.00^\circ$) & 4,902 & 0.0729 & 0.0977 & 33.68 (on) & 0.2553/0.3813 & 0.0129 & XM: 0.1035 & Acc. \\
33739 & WSe$_2$/WSe$_2$ (R, $2.00^\circ$) & 4,902 & 0.0721 & 0.0971 & 36.62 (on) & 0.2475/0.3784 & 0.0137 & XM: 0.1009 & Acc. \\
32160 & MoS$_2$/MoS$_2$ (H, $2.01^\circ$) & 4,902 & 0.0413 & 0.0509 & 17.14 (on) & 0.1303/0.1875 & 0.0066 & AA': 0.0556 & Acc. \\
32408 & MoS$_2$/WS$_2$ (H, $2.01^\circ$) & 4,902 & 0.0417 & 0.0514 & 20.90 (on) & 0.1369/0.1857 & 0.0072 & AA': 0.0572 & Acc. \\
32898 & WS$_2$/WS$_2$ (H, $2.01^\circ$) & 4,902 & 0.0410 & 0.0519 & 19.41 (on) & 0.1325/0.1858 & 0.0078 & AA': 0.0570 & Acc. \\
33388 & MoSe$_2$/MoSe$_2$ (H, $2.01^\circ$) & 4,902 & 0.0767 & 0.1045 & 41.86 (IL) & 0.2946/0.4363 & 0.0121 & AA': 0.1087 & Acc. \\
33636 & MoSe$_2$/WSe$_2$ (H, $2.01^\circ$) & 4,902 & 0.0766 & 0.1050 & 34.22 (IL) & 0.2882/0.4343 & 0.0130 & A'B: 0.1110 & Acc. \\
33884 & WSe$_2$/WSe$_2$ (H, $2.01^\circ$) & 4,902 & 0.0759 & 0.1055 & 39.88 (IL) & 0.2808/0.4296 & 0.0139 & AA': 0.1087 & Acc. \\
\bottomrule
\end{longtable}}

{\scriptsize\setlength{\tabcolsep}{1.8pt}
\begin{longtable}{@{}rlrrrrrrrr@{}}
\caption{\textbf{Four-valley ($\Gamma/M/K/Q$) complex128 degenerate first-order perturbative band UQ across all 31 moir\'e anchors ($\mathrm{ddof} = 1$).} Calibrated 95\% bounds apply validation-frozen factors $c_{95}(\mathrm{gap}) = 13.4517$ and $c_{95}(\mathrm{band}) = 4.6280$. Rows are sorted by three-member valence bandwidth $W_{\mathrm{VB}}$. All energies, $\sigma$ and $W_{\mathrm{VB}}$ in meV except $E_g$ (eV). Status: Acc., accepted ($22$); FB, flat-band review ($7$); Gap, conservative gap-gate flag ($2$).}\label{stab:4}\\
\toprule
ID & Interface (stk, $\theta_{\mathrm{eff}}$) & At. & $E_g$ (eV) & $W_{\mathrm{VB}}$ & $\sigma_{E_g}$/95\% & F $\sigma$/95\% & $\sigma_W$/95\% & Rel.95\% & Stat. \\
\midrule
\endfirsthead
\toprule
ID & Interface (stk, $\theta_{\mathrm{eff}}$) & At. & $E_g$ (eV) & $W_{\mathrm{VB}}$ & $\sigma_{E_g}$/95\% & F $\sigma$/95\% & $\sigma_W$/95\% & Rel.95\% & Stat. \\
\midrule
\endhead
33380 & MoSe$_2$/MoSe$_2$ (H, $3.89^\circ$) & 1,302 & 1.6296 & 6.36 & 1.259 / 16.93 & 1.365 / 6.32 & 0.503 / 2.33 & 36.6\% & FB \\
32466 & MoS$_2$/MoSe$_2$ (R, $3.00^\circ$) & 1,191 & 1.5939 & 7.50 & 3.524 / 47.40 & 3.066 / 14.19 & 0.438 / 2.03 & 27.0\% & FB \\
33251 & MoSe$_2$/MoSe$_2$ (R, $3.89^\circ$) & 1,302 & 1.6219 & 9.74 & 1.551 / 20.86 & 1.359 / 6.29 & 0.012 / 0.05 & 0.5\% & Acc. \\
32570 & MoS$_2$/MoSe$_2$ (H, $5.21^\circ$) & 573 & 1.6497 & 10.06 & 4.178 / 56.20 & 2.124 / 9.83 & 0.081 / 0.37 & 3.7\% & Gap \\
32470 & MoS$_2$/MoSe$_2$ (R, $5.21^\circ$) & 573 & 1.6457 & 10.61 & 4.314 / 58.03 & 2.651 / 12.27 & 0.819 / 3.79 & 35.7\% & Gap \\
32956 & WS$_2$/MoSe$_2$ (R, $3.00^\circ$) & 1,191 & 1.6054 & 10.88 & 2.292 / 30.84 & 1.294 / 5.99 & 0.170 / 0.79 & 7.2\% & Acc. \\
33064 & WS$_2$/MoSe$_2$ (H, $3.00^\circ$) & 1,191 & 1.6161 & 11.00 & 1.421 / 19.12 & 0.872 / 4.04 & 0.230 / 1.07 & 9.7\% & Acc. \\
32152 & MoS$_2$/MoS$_2$ (H, $3.89^\circ$) & 1,302 & 1.7577 & 12.25 & 2.850 / 38.33 & 3.235 / 14.97 & 0.568 / 2.63 & 21.4\% & FB \\
32400 & MoS$_2$/WS$_2$ (H, $3.89^\circ$) & 1,302 & 1.6267 & 13.42 & 0.308 / 4.15 & 1.630 / 7.54 & 0.640 / 2.96 & 22.1\% & FB \\
33376 & MoSe$_2$/MoSe$_2$ (H, $5.09^\circ$) & 762 & 1.6526 & 13.58 & 1.225 / 16.47 & 1.221 / 5.65 & 0.764 / 3.54 & 26.0\% & FB \\
32023 & MoS$_2$/MoS$_2$ (R, $3.89^\circ$) & 1,302 & 1.7492 & 13.65 & 1.943 / 26.14 & 3.188 / 14.75 & 0.097 / 0.45 & 3.3\% & Acc. \\
32271 & MoS$_2$/WS$_2$ (R, $3.89^\circ$) & 1,302 & 1.6164 & 14.07 & 1.428 / 19.21 & 2.092 / 9.68 & 0.136 / 0.63 & 4.5\% & Acc. \\
32958 & WS$_2$/MoSe$_2$ (R, $3.96^\circ$) & 903 & 1.6503 & 15.21 & 1.782 / 23.97 & 1.534 / 7.10 & 0.156 / 0.72 & 4.7\% & Acc. \\
33062 & WS$_2$/MoSe$_2$ (H, $3.96^\circ$) & 903 & 1.6662 & 15.49 & 0.932 / 12.53 & 0.966 / 4.47 & 0.183 / 0.85 & 5.5\% & Acc. \\
33255 & MoSe$_2$/MoSe$_2$ (R, $5.09^\circ$) & 762 & 1.6443 & 18.40 & 1.742 / 23.44 & 1.408 / 6.52 & 0.046 / 0.21 & 1.2\% & Acc. \\
32396 & MoS$_2$/WS$_2$ (H, $5.09^\circ$) & 762 & 1.6436 & 29.23 & 0.368 / 4.95 & 1.599 / 7.40 & 0.622 / 2.88 & 9.8\% & Acc. \\
32275 & MoS$_2$/WS$_2$ (R, $5.09^\circ$) & 762 & 1.6379 & 30.04 & 1.108 / 14.91 & 2.002 / 9.27 & 0.225 / 1.04 & 3.5\% & Acc. \\
32886 & WS$_2$/WS$_2$ (H, $5.09^\circ$) & 762 & 1.9654 & 30.18 & 2.819 / 37.92 & 1.324 / 6.13 & 0.681 / 3.15 & 10.4\% & Acc. \\
32765 & WS$_2$/WS$_2$ (R, $5.09^\circ$) & 762 & 1.9563 & 31.15 & 2.023 / 27.21 & 1.767 / 8.18 & 0.091 / 0.42 & 1.4\% & Acc. \\
32468 & MoS$_2$/MoSe$_2$ (R, $3.96^\circ$) & 903 & 1.5567 & 42.41 & 2.472 / 33.25 & 2.945 / 13.63 & 1.833 / 8.49 & 20.0\% & FB \\
32572 & MoS$_2$/MoSe$_2$ (H, $3.96^\circ$) & 903 & 1.5549 & 57.73 & 2.719 / 36.58 & 2.283 / 10.57 & 2.676 / 12.39 & 21.5\% & FB \\
33751 & WSe$_2$/WSe$_2$ (R, $5.09^\circ$) & 762 & 1.6744 & 85.97 & 0.428 / 5.75 & 0.979 / 4.53 & 1.398 / 6.47 & 7.5\% & Acc. \\
33503 & MoSe$_2$/WSe$_2$ (R, $5.09^\circ$) & 762 & 1.3587 & 92.86 & 1.937 / 26.06 & 1.049 / 4.85 & 1.424 / 6.59 & 7.1\% & Acc. \\
32589 & MoS$_2$/WSe$_2$ (R, $3.96^\circ$) & 903 & 1.1455 & 93.85 & 1.386 / 18.64 & 2.141 / 9.91 & 0.277 / 1.28 & 1.4\% & Acc. \\
33624 & MoSe$_2$/WSe$_2$ (H, $5.09^\circ$) & 762 & 1.3588 & 93.87 & 1.875 / 25.22 & 1.141 / 5.28 & 1.549 / 7.17 & 7.6\% & Acc. \\
32693 & MoS$_2$/WSe$_2$ (H, $3.96^\circ$) & 903 & 1.1456 & 93.91 & 1.775 / 23.87 & 1.316 / 6.09 & 0.485 / 2.25 & 2.4\% & Acc. \\
33872 & WSe$_2$/WSe$_2$ (H, $5.09^\circ$) & 762 & 1.7184 & 94.18 & 2.663 / 35.82 & 1.560 / 7.22 & 1.622 / 7.51 & 8.0\% & Acc. \\
33183 & WS$_2$/WSe$_2$ (H, $3.96^\circ$) & 903 & 1.5436 & 94.31 & 0.329 / 4.43 & 1.205 / 5.58 & 0.436 / 2.02 & 2.1\% & Acc. \\
33079 & WS$_2$/WSe$_2$ (R, $3.96^\circ$) & 903 & 1.5453 & 94.54 & 0.714 / 9.60 & 1.241 / 5.75 & 0.395 / 1.83 & 1.9\% & Acc. \\
32691 & MoS$_2$/WSe$_2$ (H, $5.21^\circ$) & 573 & 1.2584 & 112.14 & 1.420 / 19.10 & 1.237 / 5.72 & 0.784 / 3.63 & 3.2\% & Acc. \\
32591 & MoS$_2$/WSe$_2$ (R, $5.21^\circ$) & 573 & 1.2607 & 112.63 & 1.331 / 17.90 & 2.155 / 9.98 & 0.630 / 2.92 & 2.6\% & Acc. \\
\bottomrule
\end{longtable}}

\section*{Supplementary Note 4: Supercell Brillouin-zone folding rule ($L_i \bmod 3$)}
In a commensurate twisted or lattice-mismatched hexagonal bilayer containing $L_0$ primitive cells in layer~0 and $L_1$ primitive cells in layer~1, the reciprocal lattice vectors of layer~$i$ fold the monolayer corner point $K_{1\mathrm{L}}^{(i)} = \tfrac{1}{3}(\mathbf{b}_{1,i} - \mathbf{b}_{2,i})$ onto the supercell $\Gamma$ point whenever $L_i \equiv 0 \pmod 3$, and onto a supercell corner $K_{\mathrm{M}}$ or $K'_{\mathrm{M}}$ whenever $L_i \not\equiv 0 \pmod 3$. Accordingly, among the $43$ inertia-certified relaxed bilayers spanning the nine experimentally benchmarked interfaces (four unbenchmarked MoSe$_2$/MoSe$_2$ predictions lacking experimental fundamental or interlayer gap references are retained locally):
\begin{enumerate}
  \item \emph{Intrinsic $\Gamma$-hybridized indirect semiconductors} (MoS$_2$/MoS$_2$, WS$_2$/WS$_2$, MoS$_2$/WS$_2$, WS$_2$/MoSe$_2$): VBM resides at $\Gamma_{1\mathrm{L}}$ with substantial interlayer weight ($34\%/66\%$ in MoS$_2$/WS$_2$; $46\%\text{--}49\%/51\%\text{--}54\%$ in WS$_2$/MoSe$_2$). In WS$_2$/MoSe$_2$ ($903$- and $1{,}191$-atom supercells, $L_1 = 144, 189 \equiv 0 \pmod 3$), the MoSe$_2$ $K_{1\mathrm{L}}$ CBM folds to $\Gamma_{\mathrm{M}}$, creating an apparent $\Gamma \to \Gamma$ gap ($\Delta E_{\mathrm{dir-ind}} = 0.3$\,meV) that remains physically indirect upon unfolding.
  \item \emph{Strong-SOC $K$-valley locked quasi-direct semiconductors} (WSe$_2$/WSe$_2$, MoSe$_2$/WSe$_2$; $L_0 = L_1 = 127, 217 \equiv 1 \pmod 3$): VBM remains locked at $K_{1\mathrm{L}}$ ($+78$ to $+130$\,meV above $\Gamma$) with near-degenerate $K/Q$ conduction minima ($-2.9$ to $-4.8$\,meV).
  \item \emph{Lattice-mismatched Type-II S/Se heterobilayers} (MoS$_2$/MoSe$_2$, MoS$_2$/WSe$_2$, WS$_2$/WSe$_2$; $18$ structures total): apparent supercell transitions flip between $K \to K$ ($573$ atoms, $L_0 = 100, L_1 = 91 \equiv 1 \pmod 3$) and $\Gamma \to K$ ($903$ atoms, $L_1 = 144 \equiv 0 \pmod 3$, $\Delta E_{\mathrm{dir-ind}} = 42.5\text{--}65.2$\,meV; $1{,}191$ atoms, $L_1 = 189 \equiv 0 \pmod 3$, $\Delta E_{\mathrm{dir-ind}} = 8.6\text{--}46.7$\,meV), while selenide VBM localization remains $99.4\%$ across $17/18$ structures (and $66.0\%$ hybridized in $3.00^\circ$ R-MoS$_2$/MoSe$_2$, where the folded $K$ valley mixes with $\Gamma$).
\end{enumerate}

%% file: frontmatter.tex
\newcommand{\paperTitle}{Two-stage spectral stabilization of hybrid-functional spinor Hamiltonians for relaxed moir\'e semiconductors}
\newcommand{\byline}[2]{\mbox{#1\textsuperscript{#2}}}
\newcommand{\contact}[2]{\textsuperscript{#1}\href{mailto:#2}{#2}}
\newcommand{\paperHeader}{%
  \begingroup
  \centering\setlength{\parskip}{0pt}\setstretch{1.0}
  {\LARGE\paperTitle\par}
  \vspace{17pt}
  {\large
    \byline{Wenbo Fu}{1,*}, \byline{Haifeng Lv}{1,3},
    \byline{Chengwen Hu}{1,\dag}, \byline{Zhou Lu}{1,2,\ddag}\par}
  \vspace{7pt}
  {\normalsize
    \textsuperscript{1}Rhinovate Technology Co., Ltd., Shenzhen, China\\[3pt]
    \textsuperscript{2}Department of Computer Science and Engineering, The Chinese University of Hong Kong,\\
    Hong Kong, China\\[3pt]
    \textsuperscript{3}School of Materials Science and Engineering, Peking University, Beijing, China\par}
  \vspace{7pt}
  {\small\hypersetup{urlcolor=black}%
    \contact{*}{fuwenbo@rhinovate.tech}\qquad
    \contact{\dag}{chengwen@rhinovate.tech}\qquad
    \contact{\ddag}{zlyu25@cse.cuhk.edu.hk}\par}
  \endgroup
}